\documentclass[11pt,a4paper]{article}
\usepackage[T1]{fontenc}
\usepackage[utf8]{inputenc}
\usepackage[english]{babel}
\usepackage{lmodern}
\usepackage[a4paper,margin=22mm]{geometry}
\usepackage{microtype}
\usepackage{amsmath,amssymb,bm}
\usepackage{graphicx}
\usepackage{booktabs,tabularx,multirow}
\usepackage{caption,subcaption}
\usepackage{enumitem,multicol}
\usepackage{placeins}
\usepackage{csquotes}
\usepackage[backend=biber,style=numeric-comp,sorting=none,maxcitenames=2,maxbibnames=99,url=false,giveninits=true]{biblatex}
\usepackage[hidelinks]{hyperref}
\hypersetup{pdftitle={A Data-Driven 3D Geometry Definition for Centrifugal Compressors Applicable Across a Broad Mean-Line Design Space},pdfauthor={Issam Soukhmane and Jurg Schiffmann}}
\title{A Data-Driven 3D Geometry Definition for Centrifugal Compressors Applicable Across a Broad Mean-Line Design Space}
\author{Issam Soukhmane\thanks{Corresponding author: \texttt{issam.soukhmane@epfl.ch}} \and J\"urg Schiffmann}
\date{\small Laboratory for Applied Mechanical Design,\\
\'Ecole Polytechnique F\'ed\'erale de Lausanne, Neuch\^atel 2000, Switzerland}
\begin{document}
\maketitle
\begin{abstract}
This work investigates the influence of 3D geometry on centrifugal-compressor performance and develops a data-driven 3D geometry definition applicable across a broad mean-line design space. Seven mean-line geometries were selected and, for each, approximately 100 3D geometries were generated by varying the meridional contours, blade-angle distributions, leading-edge position, and compressor axial length. Their performance, in terms of operating mass-flow range and peak total-to-total isentropic efficiency, was evaluated using 3D RANS simulations. The resulting data were used to derive a Data-Driven Mean-Line-Based 3D Geometry Definition (DMB). The DMB definition was first assessed against the training datasets and subsequently validated against the Aungier reference definition on 82 previously unseen mean-line geometries (overall, 11601 CFD simulations were performed throughout the study). The DMB definition generally achieves larger mass-flow ranges and higher peak efficiencies. The increase in mass-flow range is primarily attributed to higher choke mass flows. A loss breakdown analysis provides insight into the improved efficiency, revealing lower aerodynamic losses in both the wall and core regions of the flow domain. The DMB definition favors low-curvature meridional contours and blade-angle distributions predominantly below the corresponding linear distributions. The proposed definition provides a consistent procedure for constructing performant 3D geometries from prescribed mean-line designs and can support the generation of CFD datasets for the development and calibration of centrifugal compressor mean-line models.
\end{abstract}


\section{Introduction}
    The first development of a computer program for the mean-line modeling of centrifugal compressors dates back to Galvas \cite{galvas_fortran_1973}. This modeling approach divides the compressor into a series of control volumes, within which conservation equations for mass, energy, and rothalpy are combined with empirical loss correlations to determine the thermodynamic and kinematic properties at each outlet. The predictive accuracy of these models depends strongly on the loss correlations used to represent the effects of different flow phenomena on compressor performance as a function of the mean-line geometry. In the impeller, the principal loss mechanisms include incidence \cite{galvas_fortran_1973}, skin friction \cite{skin1,skin2}, blade loading and diffusion \cite{diffusion1,diffusion2}, and tip leakage \cite{tiploss}. Losses occurring in the diffuser \cite{stanitz1952one,diffuser2} and volute \cite{volute} have also been extensively investigated. Detailed accounts of centrifugal-compressor mean-line modeling methodologies are provided by Whitfield and Baines \cite{whitfield1990design} and Aungier \cite{aungier_book}.
    
    With CFD becoming increasingly computationally affordable, large datasets can now be generated to support the development of improved mean-line models. For example, Brind \cite{brind2025data} generated a CFD dataset comprising 3708 centrifugal compressor mean-line geometries sampled from an eight-dimensional design space and fitted a polynomial model to predict total-to-total isentropic efficiency. However, it is important to note that the mean-line geometry parameters do not uniquely define the corresponding 3D geometry, as features such as blade angle distributions and meridional contours are not accounted for. Consequently, a given mean-line geometry can correspond to a wide range of 3D geometries with potentially different aerodynamic performance. This is demonstrated by Châtel and Verstraete \cite{chatel}, who improved by 3.9\% the peak total-to-total isentropic efficiency of the SRV2 radial compressor solely through the optimization of 3D geometry variables while keeping the mean-line geometry fixed.
\subsection{Nature of the Issues}
Two main issues motivate the present work. First, the influence of 3D geometry on compressor performance has not been systematically quantified across a broad range of mean-line geometries. Consequently, it remains unclear whether consistent relationships between 3D geometric features and aerodynamic performance can be identified across different compressor designs. Second, a mean-line geometry does not uniquely determine its corresponding 3D geometry. This introduces an additional source of variability when CFD datasets are generated for the development or calibration of mean-line models, since the aerodynamic performance associated with a given mean-line geometry also depends on its 3D realization. A general 3D geometry definition applicable across different mean-line designs is therefore needed to provide a consistent basis for generating such CFD datasets.

\subsection{Goals and Objectives}
The goal of this investigation is to derive a data-driven 3D geometry definition that provides favorable aerodynamic performance across a broad range of centrifugal-compressor mean-line designs. The objectives are:
\begin{enumerate}
    
    \item Parameterization of the main 3D geometric degrees of freedom and quantification of their influence on compressor performance across several mean-line designs.
    
    \item Development of a data-driven 3D geometry definition for centrifugal compressors applicable across a broad mean-line design space.
    
    \item Characterization of the geometric features and aerodynamic behavior associated with the resulting 3D geometry definition.
\end{enumerate}

\subsection{Scope of the Paper}
A broad mean-line design space representative of Heating Ventilation and Air Conditioning (HVAC) applications is first sampled in terms of geometry, working fluid, and inlet thermodynamic conditions. Seven mean-line geometries are then selected and, for each, approximately 100 3D geometries are generated by varying the meridional contours, blade-angle distributions, main-blade leading-edge position, and compressor axial length. Their aerodynamic performance is evaluated using CFD, and the resulting datasets are used to derive a Data-Driven Mean-Line-Based (DMB) 3D Geometry Definition, hereafter referred to as the DMB definition.

The DMB definition is assessed on the seven mean-line geometries used for its derivation by comparing its CFD performance, together with that of the Aungier reference geometry, against the corresponding training datasets. Its generalization is then evaluated on 82 additional mean-line geometries that were not used during training. For each unseen mean-line geometry, both the DMB and Aungier 3D geometries are constructed and simulated with CFD, enabling an out-of-sample comparison of operating mass-flow range and peak efficiency. Finally, a loss breakdown based on entropy production is used to highlight the differences in aerodynamic behaviour between the two 3D geometry definitions.

\section{Methodology}

\subsection{Mean-line Geometry Definition and Sampling}
\label{sec:meanline_sampling}

\begin{figure}[!htbp]
    \centering
        \includegraphics[width=0.66\linewidth]{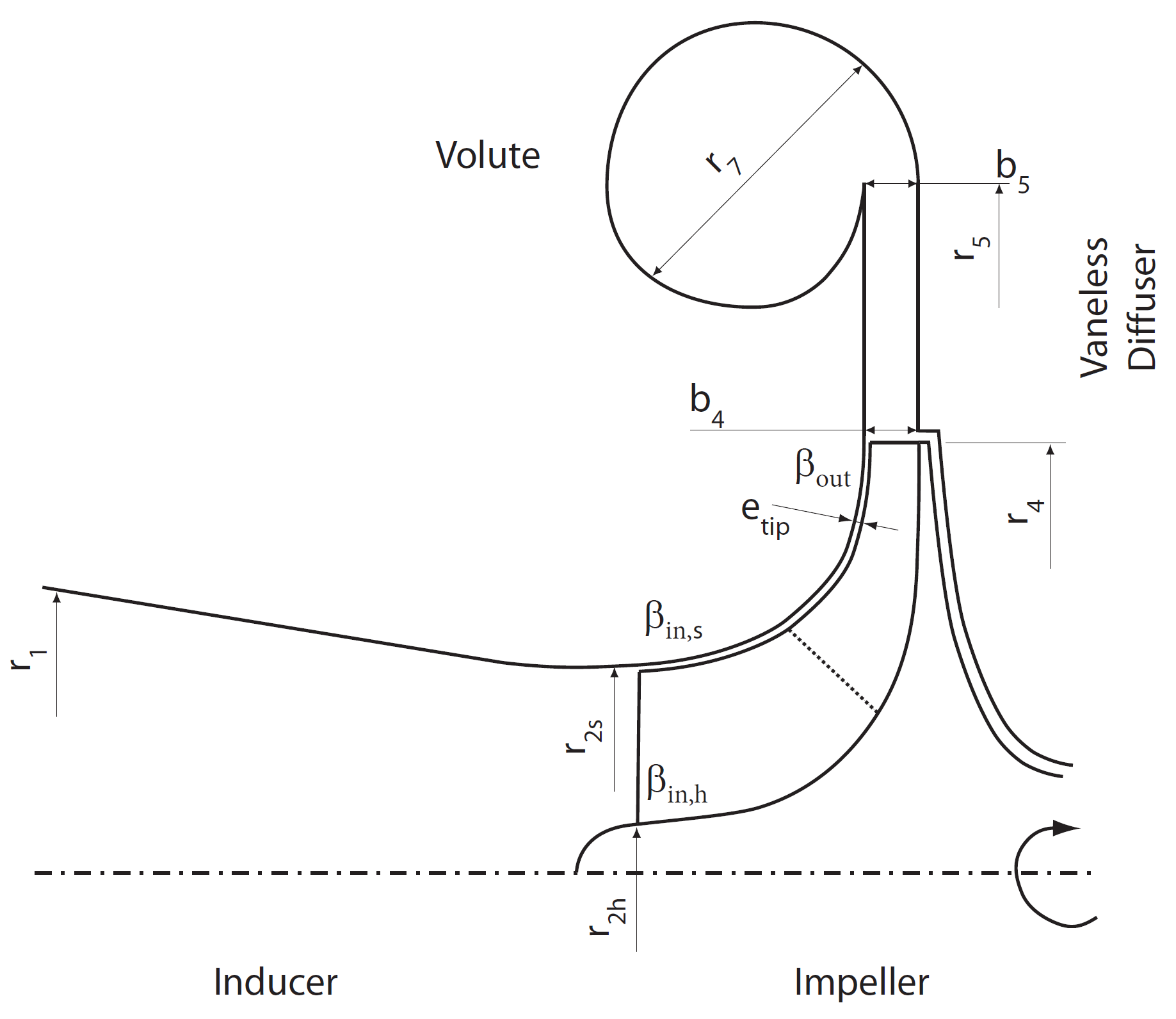}
    
    \caption{Definition of the mean-line geometry parameters.}
    \label{fig:meanline_geometry}
\end{figure}

The mean-line geometry of the centrifugal compressor is defined by the parameters illustrated in Fig.~\ref{fig:meanline_geometry}. The impeller outlet radius, $r_4$, defines the characteristic length scale of the machine. The remaining dimensional quantities are therefore primarily expressed as ratios with respect to $r_4$ or other local geometric dimensions. This dimensionless parameterization enables geometrically similar features to be sampled over a broad range of compressor sizes.

The impeller inlet is defined by the shroud radius $r_{2s}$ and hub radius $r_{2h}$, while the impeller outlet is defined by $r_4$ and the blade height $b_4$. The diffuser outlet radius is denoted by $r_5$. The blade geometry is further characterized by the number of main blades $Z$, with an equal number of splitter blades, the shroud and hub inlet blade angles $\beta_{\mathrm{in,s}}$ and $\beta_{\mathrm{in,h}}$, respectively, the outlet blade angle $\beta_{\mathrm{out}}$, and the blade thickness-to-pitch ratio $t/p$, where $p$ is the circumferential pitch measured as the circular-arc distance between two consecutive blade trailing edges. The tip clearance $e_{\mathrm{tip}}$ is normalized by the impeller outlet blade height $b_4$. $R_a$ represents the arithmetic roughness of the compressor surfaces.

In addition to the geometric parameters, the design space includes the working fluid and inlet thermodynamic conditions to cover a broad range of compressor designs relevant to HVAC applications. The considered fluids comprise propane, butane, carbon dioxide, ammonia, R1234yf, and R1233zd(E), thereby including natural and fourth-generation refrigerants.

\begin{figure}[!htbp]
    \centering
        \includegraphics[width=0.68\linewidth]{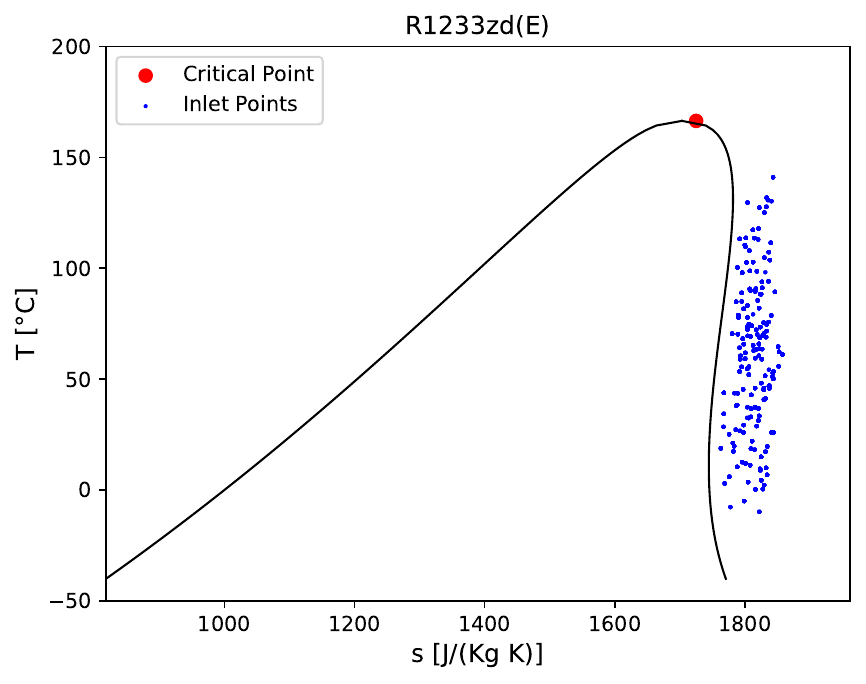}
    
    \caption{T-s diagram highlighting the inlet conditions sampled for R1233zd(E).}
    \label{fig:inletconditions}
\end{figure}

The inlet state of the first compressor stage is determined from the sampled evaporation temperature $T_{\mathrm{evap}}$ and superheat $\Delta T_{\mathrm{sh}}$. The saturation pressure corresponding to $T_{\mathrm{evap}}$ defines the first-stage inlet pressure, while the inlet temperature is obtained by applying the prescribed superheat. To also represent downstream stages of multistage compression systems, an additional parameter $\mathrm{PR}_{\mathrm{previous}}$ is introduced. Starting from the first-stage inlet state, the fluid is isentropically compressed to a pressure $P_{\mathrm{in}} = \mathrm{PR}_{\mathrm{previous}}\,P_{\mathrm{evap}}$, and the corresponding isentropic state is used as the compressor inlet condition. Fig.~\ref{fig:inletconditions} illustrates the inlet conditions sampled using the adopted strategy.

For each sampled combination of geometry, fluid, and inlet conditions, the operating rotational speed was determined using a surrogate model \cite{Massoudi2022RobustDU} based on the mean-line model introduced in \cite{schiffmann2010design}. The model was evaluated over a wide range of flow coefficients $\phi \in [0.003,\,0.3]$ and machine Mach numbers $M_U \in [0.5,\,1.8]$, where $\phi = \dot{m}/(\rho_{0,1} d_4^2 U_4)$ and $M_U = U_4/a_{0,1}$. The resulting speedlines form a compressor map, from which the speedline located at 60\% of the range of valid rotational speeds was selected. This procedure provides an operating speed adapted to each sampled geometry and thermodynamic condition rather than imposing a common dimensional or nondimensional rotational speed across the entire design space. The resulting machines exhibit pressure ratios at the best-efficiency point (BEP) ranging approximately from 1.4 to 2.7.

{The CFD datasets used throughout this investigation are generated by sampling the mean-line design space using a Sobol sequence. The design space comprises geometric and operating-condition parameters, whose bounds are summarized in Table~\ref{tab:meanline_sampling}}. 

\begin{table}[!htbp]
    \centering
    \caption{Sampling bounds for the mean-line geometry parameters and operating conditions.}
    \label{tab:meanline_sampling}
    \begin{tabular}{ll}
        \hline
        \textbf{Parameter} & \textbf{Range} \\
        \hline
        $r_4$
            & $[5,\,75]$ mm \\

        $r_{2s}/r_4$
            & $[0.3,\,0.8]$ \\

        $r_{2h}/r_{2s}$
            & $[0.1,\,0.5]$ \\

        $b_4/r_4$
            & $[0.03,\,0.3]$ \\

        $r_5/r_4$
            & $[1.3,\,1.7]$ \\

        $t/p$
            & $[0.02,\,0.1]$ \\

        $e_{\mathrm{tip}}/b_4$
            & $[0.02,\,0.2]$ \\

        $Z$
            & $[7,\,17]$ \\

        $\beta_{\mathrm{out}}$
            & $[20,\,60]^\circ$ \\

        $R_a$
            & $\{0.1,\,0.2,\,0.4,\,0.8,\,1.6,\,3.2,\,6.3\}$ $\mu$m \\

        $T_{\mathrm{evap}}$
            & $[-40,\,40]\,^\circ$C \\

        $\Delta T_{\mathrm{sh}}$
            & $[2,\,20]\,^\circ$C \\

        $\mathrm{PR}_{\mathrm{previous}}$
            & $[1,\,8]$ \\

        Fluid
            & \begin{tabular}[t]{@{}l@{}}
              Propane, butane, carbon dioxide, ammonia,\\
              R1234yf, R1233zd(E)
              \end{tabular} \\
        \hline
    \end{tabular}
\end{table}

\subsection{3D Geometry Definition and Sampling}

For each sampled mean-line geometry, the corresponding 3D geometry must be defined. In particular, the mean-line parameters do not uniquely determine the meridional contours, blade angle distributions, blade leading-edge location, or compressor axial length. These additional degrees of freedom were parameterized using six variables and sampled independently for each mean-line geometry.

Both the meridional contours and blade angle distributions were constructed using rational quadratic Bézier curves. Given three control points $\mathbf{P}_0$, $\mathbf{P}_1$, and $\mathbf{P}_2$, the curve is defined as

\begin{equation}
    \mathbf{B}(t) =
    \frac{
    (1-t)^2\mathbf{P}_0
    +2(1-t)t\,w\,\mathbf{P}_1
    +t^2\mathbf{P}_2
    }{
    (1-t)^2+2(1-t)t\,w+t^2
    },
    \qquad t\in[0,1],
    \label{eq:rational_bezier}
\end{equation}
\noindent
where $t$ is the Bézier curve parameter and does not directly represent a geometrical coordinate. Instead, it parametrically defines the position along the curve in the corresponding two-dimensional space.  The parameter $w$ denotes the weight associated with the intermediate control point $\mathbf{P}_1$. Depending on the geometrical feature being defined, either the location of $\mathbf{P}_1$ or its weight is varied to control the shape of the resulting curve.

\subsubsection{Meridional Contours}

The hub and shroud meridional contours are defined between the impeller inlet and outlet using Eq.~\ref{eq:rational_bezier}. 
For the hub contour, the three control points are defined as
$\mathbf{P}_{0,h}=(r_{2h},0)$,
$\mathbf{P}_{1,h}=(r_{2h},L_{\mathrm{comp}})$, and
$\mathbf{P}_{2,h}=(r_4,L_{\mathrm{comp}})$.
For the shroud, they are
$\mathbf{P}_{0,s}=(r_{2s},0)$,
$\mathbf{P}_{1,s}=(r_{2s},L_{\mathrm{comp}}-b_4)$, and
$\mathbf{P}_{2,s}=(r_4,L_{\mathrm{comp}}-b_4)$.

\begin{figure}[!htbp]
    \centering
        \includegraphics[width=0.76\linewidth]{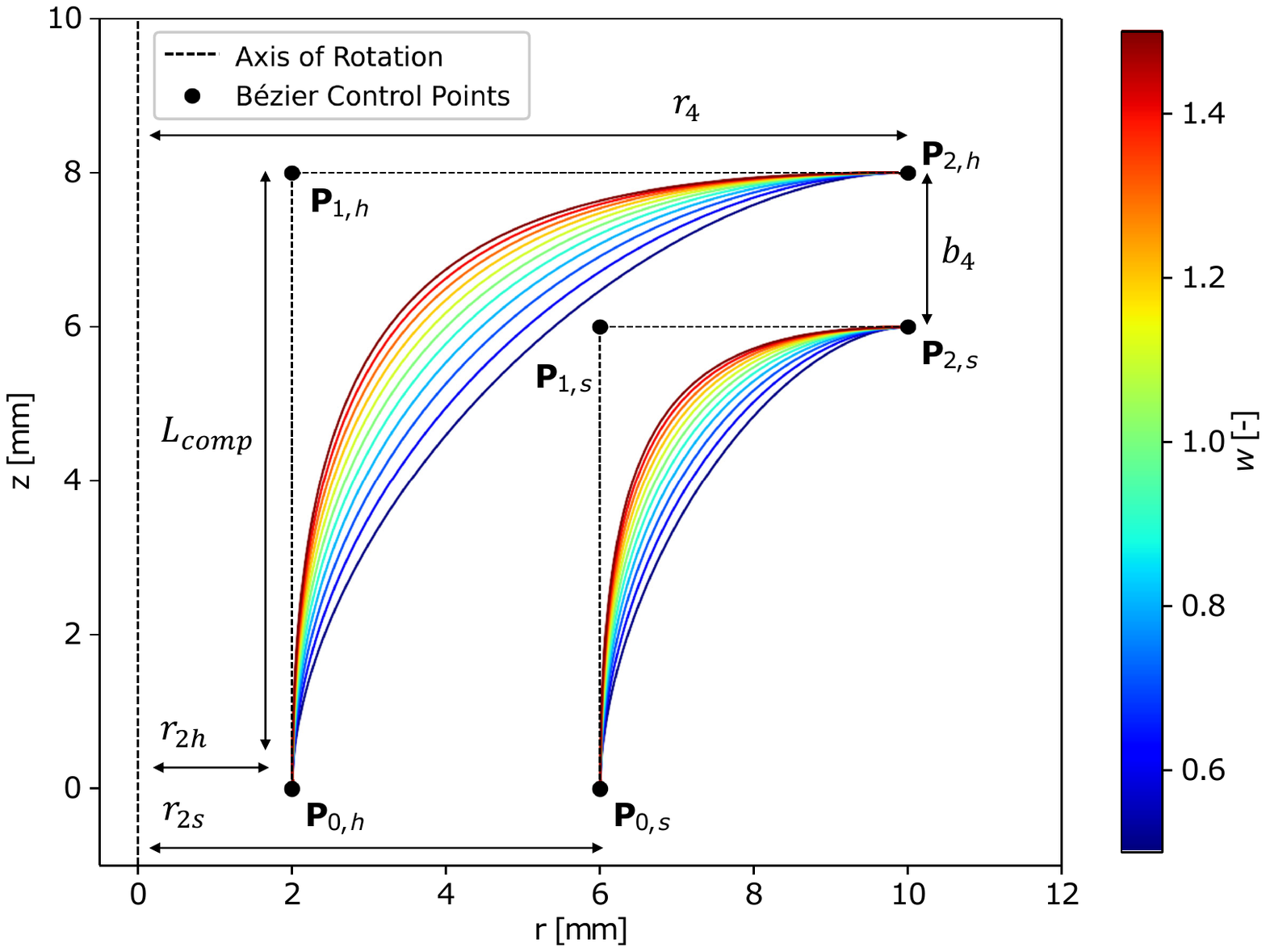}
    
    \caption{Effect of the Bézier weight $w$ on the hub and shroud meridional contours.}
    \label{fig:meridional_parameterization}
\end{figure}

Here, the coordinates are expressed as $(r,z)$, where $r$ and $z$ denote the radial and axial coordinates, respectively. The location of the control points is therefore determined by the mean-line geometry and by the compressor axial length $L_{\mathrm{comp}}$. The curvature of both contours is controlled through the weight $w$ of the intermediate Bézier control point. The same value of $w$ is applied to the hub and shroud contours. Figure~\ref{fig:meridional_parameterization} illustrates the effect of $w$ on the resulting meridional geometry.

\subsubsection{Blade Angle Distributions}

In this work, blade angles are measured with respect to the meridional direction. The blade-angle distributions are described using quadratic B\'ezier curves, with the weight of the intermediate control point fixed to unity and its position varied to control the shape of the distribution.

Two normalized meridional coordinates are distinguished. The coordinate $m\in[0,1]$ describes the complete meridional contour, with $m=0$ at the beginning of the contour and $m=1$ at the impeller outlet. The main-blade leading edge is imposed at $m=m_{\mathrm{LE}}$. Once this location is defined, a blade-local normalized meridional coordinate $\xi$ is introduced over the portion of the meridional distance occupied by the blade,

\begin{equation}
    \xi = \frac{m-m_{\mathrm{LE}}}{1-m_{\mathrm{LE}}},
    \qquad 0\leq\xi\leq1,
    \label{eq:blade_meridional_coordinate}
\end{equation}
\noindent
such that $\xi=0$ and $\xi=1$ correspond to the main-blade leading and trailing edges, respectively. The blade-angle distributions are defined as functions of $\xi$.

The blade-angle definition starts from the shroud inlet blade angle $\beta_{\mathrm{in},s}$, which is included among the sampled variables. The corresponding hub inlet blade angle is calculated by preserving the inlet incidence between hub and shroud according to

\begin{equation}
    \beta_{\mathrm{in},h}
    =
    \tan^{-1}
    \left[
        \frac{r_{2h}}{r_{2s}}
        \tan\left(\beta_{\mathrm{in},s}\right)
    \right].
    \label{eq:beta_in_hub}
\end{equation}

\begin{figure}[!htbp]
    \centering
        \includegraphics[width=0.76\linewidth]{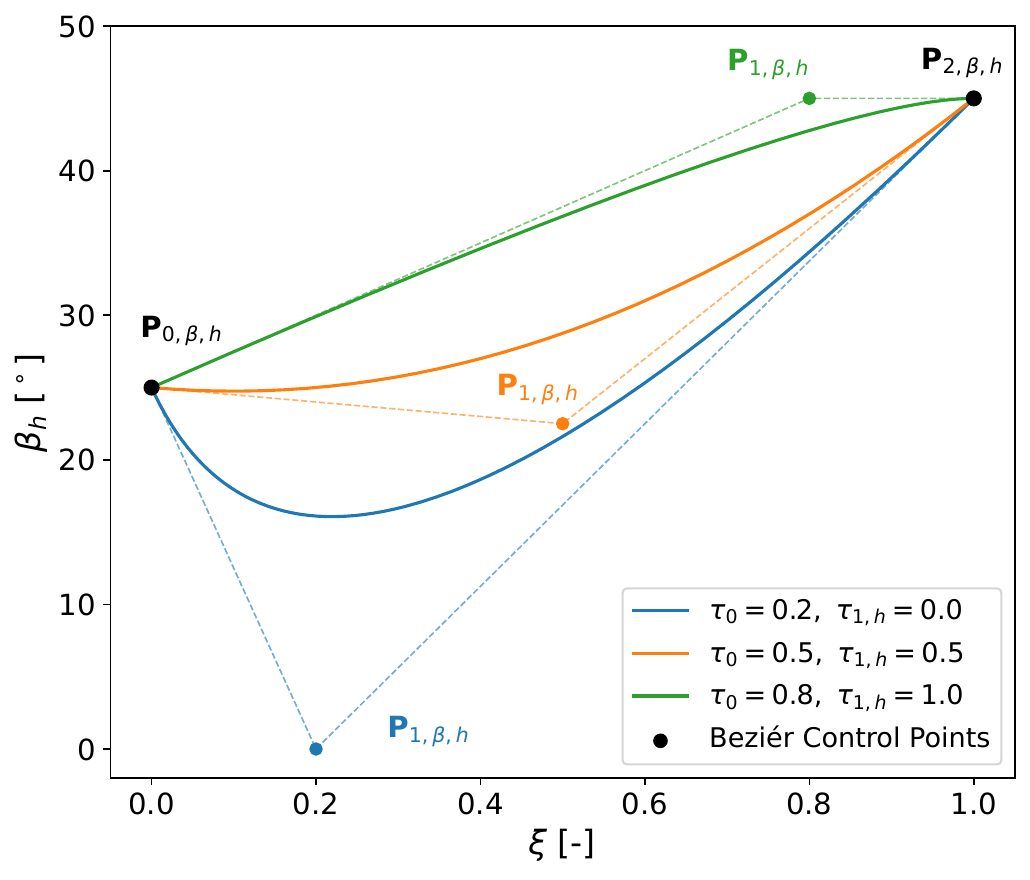}
    
    \caption{Effect of $\tau_0$ and $\tau_{1,h}$ on the hub blade-angle distribution.}
    \label{fig:bladeangle_parameterization}
\end{figure}

Once $\beta_{\mathrm{in},h}$ is determined, the hub blade-angle distribution is constructed using the control points $\mathbf{P}_{0,\beta,h}=(0,\beta_{\mathrm{in},h})$, $\mathbf{P}_{1,\beta,h}=(\tau_0,\tau_{1,h}\beta_{\mathrm{out}})$, and $\mathbf{P}_{2,\beta,h}=(1,\beta_{\mathrm{out}})$. The parameters $\tau_0$ and $\tau_{1,h}$ are sampled variables controlling the location of the intermediate control point and, consequently, the shape of the hub blade-angle distribution. In particular, $\tau_0$ controls its position along the blade-local meridional coordinate $\xi$, while $\tau_{1,h}$ determines the corresponding blade angle as a fraction of $\beta_{\mathrm{out}}$. Figure~\ref{fig:bladeangle_parameterization} illustrates the blade-angle distributions obtained for different combinations of $\tau_0$ and $\tau_{1,h}$.

The shroud blade-angle distribution is subsequently constructed using the same value of $\tau_0$. The value of $\tau_{1,s}$ is tuned such that the shroud blade-angle distribution results in the same total blade wrap angle $\theta_{\mathrm{wrap}}$ of the hub blade-angle distributions. This imposes zero rake at the blade trailing edge and reduces the number of independent parameters required to describe the blade geometry. The shroud control points are therefore $\mathbf{P}_{0,\beta,s}=(0,\beta_{\mathrm{in},s})$, $\mathbf{P}_{1,\beta,s}=(\tau_0,\tau_{1,s}\beta_{\mathrm{out}})$, and $\mathbf{P}_{2,\beta,s}=(1,\beta_{\mathrm{out}})$.

The three-dimensional blades are subsequently constructed as ruled surfaces between the resulting hub and shroud blade profiles.

\subsubsection{Leading-Edge Position and Compressor Length}

Two additional variables complete the 3D geometry definition: the main-blade leading-edge position and the compressor axial length. The main-blade leading-edge position is prescribed through $m_{\mathrm{LE}}$, i.e. its location along the normalized meridional coordinate $m$ of the complete contour. A value of $m_{\mathrm{LE}}=0$ places the leading edge at the beginning of the meridional contour, whereas increasing $m_{\mathrm{LE}}$ moves it downstream. As described above, once $m_{\mathrm{LE}}$ is imposed, the blade-local coordinate $\xi$ is introduced and used to define the blade-angle distributions between its leading and trailing edges. The splitter-blade leading edge is not independently sampled; it is positioned halfway, in terms of meridional length, between the main-blade leading edge and the impeller outlet. The compressor length is parameterized through the dimensionless ratio $L_{\mathrm{comp}}/r_4$. 

The resulting 3D geometry is therefore described by six independently sampled parameters: $w$, $\tau_0$, $\tau_{1,h}$, $\beta_{\mathrm{in},s}$, $m_{\mathrm{LE}}$ and $L_{\mathrm{comp}}/r_4$. Their sampling bounds are summarized in Table~\ref{tab:3D_sampling}. As for the mean-line geometry, the six-dimensional design space was sampled using a Sobol sequence.

\newpage

\begin{table}[!htbp]
    \centering
    \caption{Sampling bounds for the 3D geometry parameters.}
    \label{tab:3D_sampling}
    \begin{tabularx}{\columnwidth}{lX}
        \hline
        \textbf{Parameter} & \textbf{Range} \\
        \hline
        $w$                     & $[0.5,\,1.5]$ \\
        $\tau_0$                & $[0.2,\,0.8]$ \\
        $\tau_{1,h}$                & $[0.0,\,1.0]$ \\
        $\beta_{\mathrm{in},s}$ & $[40^\circ,\,70^\circ]$ \\
        $m_{\mathrm{LE}}$       & $[0.0,\,0.5]$ \\
        $L_{\mathrm{comp}}/r_4$ & $[0.5,\,1.0]$ \\
        \hline
    \end{tabularx}
\end{table}

\subsection{Reference Aungier 3D Geometry}
Aungier \cite{aungier_book} provides guidelines for constructing the 3D geometry from a prescribed mean-line design. These guidelines are adopted as a reference against which the data-driven definition developed in this work is compared (DMB 3D geometry definition). According to Aungier, the meridional contours are constructed using the largest feasible circular arc, with linear extensions where required, thereby limiting meridional curvature. The blade-angle distributions are expressed as functions of the blade-local normalized meridional coordinate $\xi$, with $\xi=0$ at the leading edge and $\xi=1$ at the trailing edge. Aungier defines blade angles relative to the tangential direction; the resulting distributions are converted to the angle convention adopted in the present work when constructing the geometry. The following parameterization is used:

\begin{align}
\beta_s(\xi)
&= 90^\circ - \beta_{in,s}
+ (\beta_{out}-\beta_{in,s})(3\xi^2-2\xi^3),
\hfill
\\
\beta_h(\xi)
&= 90^\circ - \beta_{in,h}+A\xi+B\xi^2+C\xi^3,
\hfill
\\
\bar{\beta}_h
&= 90K
+ (1-K)\frac{\beta_{out}+\beta_{in,h}}{2},
\hfill
\\
A
&= -4(\beta_{out}-2\bar{\beta}_h+\beta_{in,h}),
\hfill
\\
B
&= 11\beta_{out}-16\bar{\beta}_h+5\beta_{in,h},
\hfill
\\
C
&= -6\beta_4+8\bar{\beta}_h-2\beta_{in,h}.
\hfill
\end{align}

\noindent
where $\beta_h(\xi)$ and $\beta_s(\xi)$ represent the blade angle distributions at hub and shroud, $K$ is a coefficient controlling the hub blade-angle distribution and, consequently, the resulting blade rake. In the present work, $K$ is selected to achieve zero rake at the trailing edge, while $\beta_{\mathrm{in},s}$, $m_{\mathrm{LE}}$, and $L_{\mathrm{comp}}/r_4$ are set equal to the corresponding values of the DMB 3D geometry definition to ensure a consistent comparison.

\subsubsection{Data-Driven 3D Geometry Definition}
\label{sec:data_driven_definition}

\begin{figure}[!htbp]
    \centering
        \includegraphics[width=0.62\linewidth]{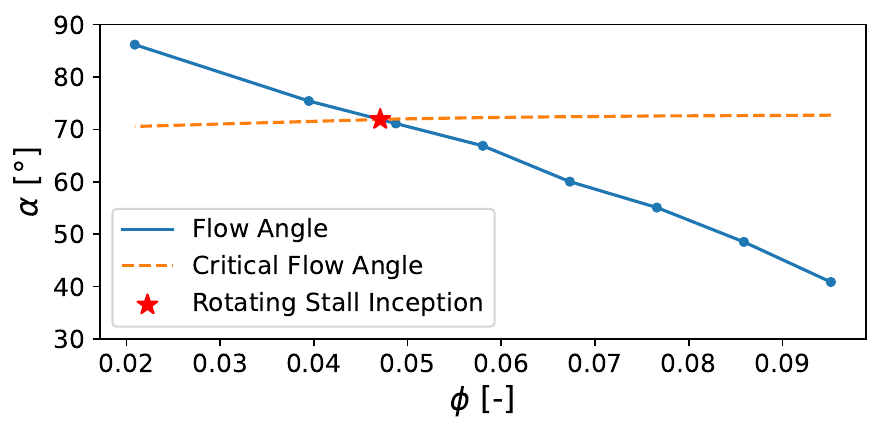}
    
    \caption{Example of the flow angle and critical flow angle evaluated along a speedline. According to the Senoo criterion \cite{senoo}, rotating-stall inception occurs at the mass flow rate at which the curves intersect.}
    \label{fig:stall}
\end{figure}

The goal of this investigation is to derive a data-driven 3D geometry definition that provides favorable aerodynamic performance across a broad range of centrifugal-compressor mean-line designs. The definition is derived from CFD data according to the following procedure:

\begin{enumerate}

    \item \textbf{CFD training dataset.}
    Seven mean-line geometries are selected (Table~\ref{tab:selected_meanlines}) and, for each of them, approximately 100 3D geometries are sampled from the six-dimensional design space defined in Table~\ref{tab:3D_sampling}. The corresponding compressor performance is evaluated using CFD. This results in seven independent CFD training datasets describing the influence of the 3D geometry parameters on the aerodynamic performance of different underlying mean-line designs.

    \item \textbf{Performance metrics.}
    Two performance metrics are considered: peak total-to-total isentropic efficiency $\eta_{tt}$ along the investigated speedline and mass-flow range,
    \begin{equation}
        \Delta \dot{m}
        =
        \dot{m}_{\mathrm{choke}}
        -
        \dot{m}_{\mathrm{stall}}.
        \label{eq:massflow_range}
    \end{equation}
    The choke mass flow rate $\dot{m}_{\mathrm{choke}}$ is obtained by imposing a total-to-static pressure ratio of 1.2. A 10-point speedline spanning from 20\% to 100\% of $\dot{m}_{\mathrm{choke}}$ is then computed. The rotating-stall mass flow rate $\dot{m}_{\mathrm{stall}}$ is estimated using the Senoo criterion \cite{senoo}, as the mass flow rate at which the flow angle and critical flow angle intersect. An example is shown in Fig.~\ref{fig:stall}.

    \item \textbf{CFD surrogate models.}
    Inexpensive surrogate models are constructed from the previously generated CFD datasets to describe the dependence of the two performance metrics on the 3D geometry parameters. For each mean-line geometry $i$, two second-order polynomial models are fitted to the corresponding CFD data using least-squares regression:
    \begin{equation}
        f_{\Delta\dot{m},i}
        \left(
        w,\tau_0,\tau_{1,h},\beta_{\mathrm{in},s},m_{\mathrm{LE}},
        \frac{L_{\mathrm{comp}}}{r_4}
        \right)
        \rightarrow \Delta\dot{m}_i,
        \label{eq:surrogate_massflow}
    \end{equation}
    \begin{equation}
        f_{\eta_{tt},i}
        \left(
        w,\tau_0,\tau_{1,h},\beta_{\mathrm{in},s},m_{\mathrm{LE}},
        \frac{L_{\mathrm{comp}}}{r_4}
        \right)
        \rightarrow \eta_{tt,i}.
        \label{eq:surrogate_efficiency}
    \end{equation}
    The surrogate models include linear, quadratic, and pairwise interaction terms (performance reported in Table \ref{tab:interpolator_accuracy}). They provide inexpensive approximations of the CFD-computed performance within the investigated 3D design space and can therefore be evaluated repeatedly during the subsequent optimization.

    \item \textbf{3D geometry definition and optimization.} {The goal is to develop an optimal 3D geometry definition that accounts for variations in the mean-line design. To this end, some of the six 3D blade geometry parameters listed in Table~\ref{tab:3D_sampling} are expressed as functions of the mean-line design variables.} In this work, the dependence on the inlet shroud-to-tip radius ratio $r_{2s}/r_4$ is explicitly considered because of its influence on the impeller inlet velocity triangle. As discussed in \cite{rusch}, increasing $r_{2s}/r_4$ increases the inlet cross-sectional area and consequently reduces the meridional velocity. At the same time, the larger inlet radius increases the blade tangential velocity. The relative inlet flow angle therefore increases with $r_{2s}/r_4$, indicating that the appropriate inlet blade geometry is expected to depend on this mean-line parameter. To capture this dependency while retaining a single general definition applicable across different mean-line geometries, $\tau_0$ and $\beta_{\mathrm{in},s}$, which strongly influence the blade geometry near the inlet, are expressed as linear functions of $r_{2s}/r_4$. Eight coefficients $C_1$--$C_8$ are introduced as optimization variables, resulting in the following 3D geometry definition:
    \begin{equation}
    \begin{aligned}
        &w = C_1, \\
        &\tau_0 = C_2\frac{r_{2s}}{r_4}+C_3, \\
        &\tau_{1,h} = C_4, \\
        &\beta_{\mathrm{in},s} = C_5\frac{r_{2s}}{r_4}+C_6, \\
        &m_{\mathrm{LE}} = C_7, \\
        &\frac{L_{\mathrm{comp}}}{r_4} = C_8.
    \end{aligned}
    \label{eq:3D_geometry_definition}
    \end{equation}

    For a given mean-line geometry, Eq.~\ref{eq:3D_geometry_definition} maps the coefficient vector $\mathbf{C}=[C_1,\ldots,C_8]$ and the corresponding value of $r_{2s}/r_4$ onto the six 3D geometry parameters used as inputs to the surrogate models in Eqs.~\ref{eq:surrogate_massflow} and~\ref{eq:surrogate_efficiency}.

    The seven mean-line geometries can exhibit substantially different absolute mass-flow ranges and peak efficiencies. To ensure a comparable weight of each mean-line geometry in the optimization, the mass-flow range and peak efficiency predicted by each surrogate are normalized by the respective maximum values recorded in the corresponding CFD dataset. Two independent objective functions are therefore defined as
    \begin{equation}
        J_{\Delta\dot{m}} =
        \sum_{i=1}^{7}
        \frac{f_{\Delta\dot{m},i}(\mathbf{C})}
             {\Delta\dot{m}_{i,\max}},
        \qquad
        J_{\eta_{tt}} =
        \sum_{i=1}^{7}
        \frac{f_{\eta_{tt,i}(\mathbf{C})}}
             {\eta_{tt,i,\max}},
        \label{eq:optimization_objectives}
    \end{equation}
    where the dependence of $f_{\Delta\dot{m},i}$ and $f_{\eta_{tt},i}$ on $\mathbf{C}$ follows from Eq.~\ref{eq:3D_geometry_definition}, and the subscript $\max$ denotes the maximum value recorded in the CFD dataset of mean-line geometry $i$.

    Two optimizations are carried out independently to maximize $J_{\Delta\dot{m}}$ and $J_{\eta_{tt}}$, resulting in one set of coefficients optimized for mass-flow range and one optimized for peak efficiency. The two sets of coefficients are finally averaged to obtain the proposed data-driven 3D geometry definition, providing a compromise between the two performance objectives.

    \item \textbf{CFD validation dataset.} To assess the generalization of the resulting definition beyond these mean-line geometries, an additional validation dataset of 82 mean-line geometries, not involved in the training or optimization procedure, is considered (visualization of their distribution with respect to the training dataset is provided in Fig. \ref{fig:violin}). For each validation mean-line geometry, only the DMB and Aungier 3D geometry definitions are constructed and evaluated using CFD; no additional sampling of the six-dimensional 3D design space is performed. Parameters shared between the two definitions, including $\beta_{\mathrm{in},s}$, $m_{\mathrm{LE}}$, and $L_{\mathrm{comp}}/r_4$, are imposed identically. The comparison therefore primarily assesses the different meridional contours and blade-angle distributions associated to the two definitions.

\end{enumerate}

\begin{table}[!htbp]
    \centering
    \caption{Geometric and operating parameters of the seven mean-line designs selected for the 3D geometry analysis. The parameters $N_s$, $D_s$, $\phi$, and $M_U$ are evaluated at the best-efficiency point (BEP) of the compressor maps obtained using the procedure described in Section~\ref{sec:meanline_sampling}.}
    \label{tab:selected_meanlines}
    \resizebox{\textwidth}{!}{%
    \begin{tabular}{ccccccccccccccl}
        \hline
        Design
        & $r_4$
        & $b_4/r_4$
        & $r_5/r_4$
        & $r_{2s}/r_4$
        & $r_{2h}/r_{2s}$
        & $e_{\mathrm{tip}}/b_4$
        & $t/p$
        & $Z$
        & $\beta_{\mathrm{out}}$
        & $N_s$
        & $D_s$
        & $\phi$
        & $M_U$
        & Fluid \\
        & [mm] & [-] & [-] & [-] & [-] & [-] & [-]
        & [-] & [$^\circ$] & [-] & [-] & [-] & [-] & \\
        \hline
        1 & 5.24  & 0.282 & 1.461 & 0.485 & 0.315 & 0.1866 & 0.0745 & 16 & 38.59 & 0.7762 & 3.1462 & 0.0827 & 0.5481 & Propane \\
        2 & 15.19 & 0.249 & 1.506 & 0.710 & 0.357 & 0.1492 & 0.0623 & 16 & 26.85 & 1.2465 & 2.0874 & 0.1764 & 0.6605 & R1233zd(E) \\
        3 & 33.11 & 0.253 & 1.577 & 0.761 & 0.206 & 0.1587 & 0.0229 & 9  & 41.83 & 1.8765 & 1.7558 & 0.1969 & 0.9353 & R1234yf \\
        4 & 40.44 & 0.168 & 1.346 & 0.608 & 0.307 & 0.0627 & 0.0703 & 16 & 40.72 & 1.1085 & 2.5168 & 0.1132 & 0.5963 & Propane \\
        5 & 43.37 & 0.299 & 1.574 & 0.541 & 0.246 & 0.1474 & 0.0709 & 14 & 25.92 & 0.8890 & 2.7037 & 0.1138 & 0.5802 & Butane \\
        6 & 67.94 & 0.100 & 1.435 & 0.719 & 0.365 & 0.0932 & 0.0317 & 13 & 52.49 & 0.9516 & 3.2525 & 0.0611 & 1.1615 & R1234yf \\
        7 & 69.58 & 0.126 & 1.683 & 0.540 & 0.442 & 0.0390 & 0.0965 & 14 & 54.16 & 0.9613 & 3.1152 & 0.0688 & 0.6605 & R1233zd(E) \\
        \hline
    \end{tabular}%
    }
\end{table}

\begin{table}[!htbp]
\centering
\caption{Mean absolute errors and coefficients of determination of the second-order polynomial interpolators for mass-flow range and peak total-to-total isentropic efficiency.}
\label{tab:interpolator_accuracy}
\begin{tabular}{ccccc}
\hline
& \multicolumn{2}{c}{$\Delta\dot{m}$} & \multicolumn{2}{c}{$\eta_{tt}$} \\
\cline{2-3}\cline{4-5}
Design & MAE [\%] & $R^2$ [-] & MAE [\%] & $R^2$ [-] \\
\hline
1 & 12.892 & 0.631 & 0.402 & 0.943 \\
2 & 5.109  & 0.628 & 0.412 & 0.957 \\
3 & 2.171  & 0.912 & 1.034 & 0.927 \\
4 & 1.097  & 0.992 & 0.483 & 0.955 \\
5 & 11.358 & 0.511 & 1.185 & 0.737 \\
6 & 1.083  & 0.982 & 0.670 & 0.887 \\
7 & 2.197  & 0.980 & 0.625 & 0.944 \\
\hline
\end{tabular}
\end{table}

\begin{figure}[!htbp]
    \centering
        \includegraphics[width=0.9\linewidth]{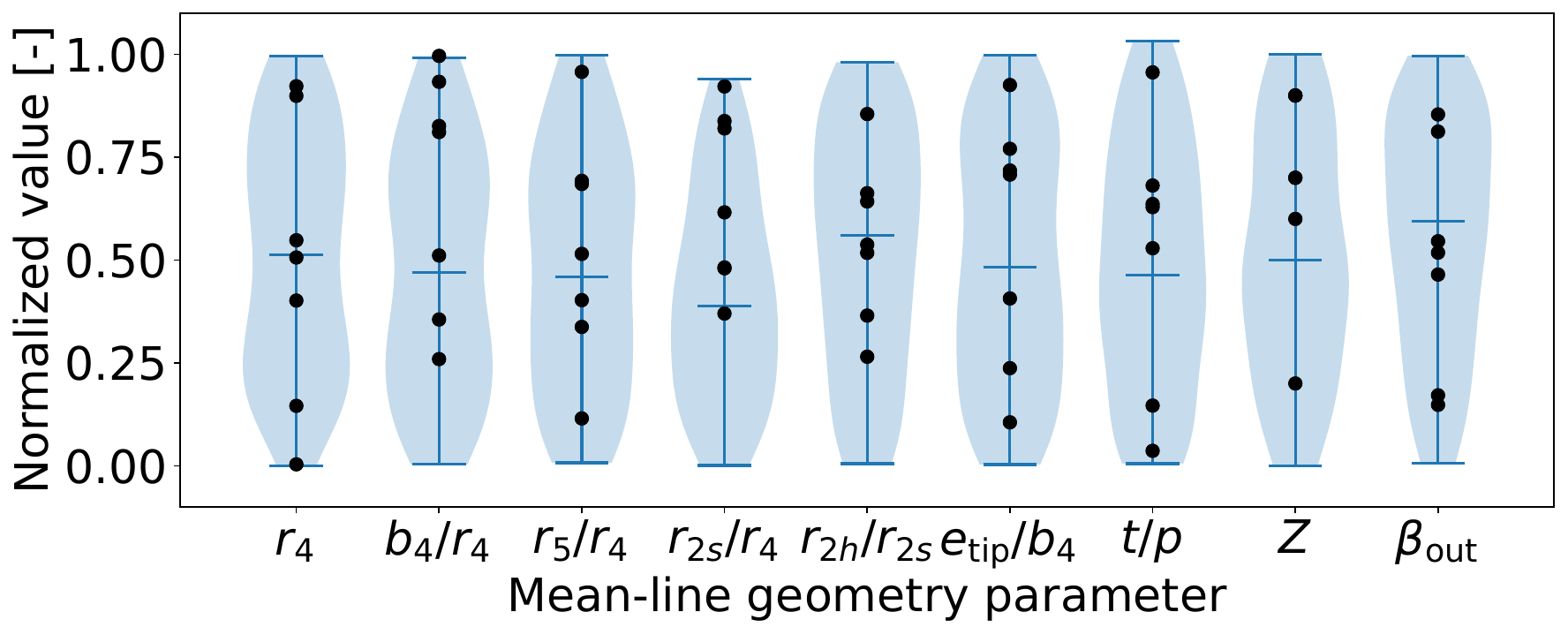}
    
    \caption{Distribution of the normalized geometric parameters for the 82 mean-line designs constituting the validation dataset, represented by violin plots. Black markers indicate the seven mean-line designs constituting the training dataset.}
    \label{fig:violin}
\end{figure}

\subsection{CFD Setup}

ANSYS CFX 25.1 was used to perform 3D RANS simulations of the centrifugal compressors. The computational domain consists of a single passage including the inducer, impeller, and diffuser. The SST turbulence model was adopted. According to Schlichting and Gersten \cite{schlichting_boundary-layer_2017}, the equivalent sand-grain roughness $k_s$ may be estimated as $k_s=3.5\,R_a$. Adiabatic walls were assumed. A frozen-rotor approach was used to interface the rotating and stationary subdomains. REFPROP was used to generate the RGP tables describing the thermodynamic properties of the working fluids, with interpolation relative errors below $10^{-4}$. Only simulations with RMS residuals below $10^{-4}$ and relative variations in total-to-total pressure ratio and isentropic efficiency below $0.5\%$ over the last 20 iterations were retained. The relative variation was calculated as the difference between the maximum and minimum values, normalized by their mean.

TurboGrid was used to generate the meshes. A mesh-refinement study was conducted on the seven mean-line geometries listed in Table~\ref{tab:selected_meanlines}, each with a randomly sampled 3D geometry within the bounds reported in Table~\ref{tab:3D_sampling}, to account for the broad range of geometric configurations considered in this work. Four refinement levels, denoted $N=1$--$4$, were considered. The corresponding TurboGrid Global Size Factors were $0.50$, $0.75$, $1.00$, and $1.50$, respectively, while the Factor Base and Factor Ratio were kept constant at $3.0$ and $1.0$. The Global Size Factor controls the overall mesh resolution, refining both the boundary layer and the passage, whereas Factor Base and Factor Ratio control the boundary-layer refinement. The resulting meshes contained approximately $0.1$--$0.4$, $0.4$--$1.0$, $1.0$--$2.3$, and $3.6$--$11.7$ million cells for $N=1$, $N=2$, $N=3$, and $N=4$, respectively. Mesh $N=3$ was selected for the generation of the CFD data used throughout this study.
\begin{table}[!htbp]
\centering
\caption{Mesh-refinement study for the seven selected mean-line geometries. Errors are evaluated relative to the finest mesh ($N=4$). The selected-mesh error corresponds to $N=3$, while the worst error is the maximum error among meshes $N=1$--$3$.}
\label{tab:mesh_refinement}
\begin{tabular}{c cc cc}
\hline
& \multicolumn{2}{c}{$\eta_{tt}$ error [\%]}
& \multicolumn{2}{c}{$PR_{tt}$ error [\%]} \\
\cline{2-3}\cline{4-5}
\\
Design
& \shortstack{Selected\\Mesh}
& \shortstack{Worst\\Mesh}
& \shortstack{Selected\\Mesh}
& \shortstack{Worst\\Mesh} \\
\hline
1 & 0.516 & 1.866 & 0.889 & 1.949 \\
2 & 0.333 & 1.153 & 0.219 & 0.472 \\
3 & 0.507 & 0.987 & 0.159 & 0.746 \\
4 & 0.106 & 0.495 & 0.084 & 0.176 \\
5 & 0.500 & 1.180 & 0.033 & 0.509 \\
6 & 0.093 & 1.437 & 0.227 & 0.652 \\
7 & 0.519 & 0.519 & 0.191 & 0.555 \\
\hline
Mean & 0.368 & 1.091 & 0.257 & 0.723 \\
Max. & 0.519 & 1.866 & 0.889 & 1.949 \\
\hline
\end{tabular}
\end{table}

The sensitivity to mesh refinement was quantified in terms of total-to-total isentropic efficiency $\eta_{tt}$ and pressure ratio $PR_{tt}$, using the finest mesh ($N=4$) as reference. Table~\ref{tab:mesh_refinement} reports, for each mean-line geometry, the error obtained with the selected mesh ($N=3$) and the largest error observed among the three coarser meshes ($N=1$--$3$). For the selected mesh, the mean relative deviations from the finest mesh are $0.37\%$ for $\eta_{tt}$ and $0.26\%$ for $PR_{tt}$, with maximum deviations of $0.52\%$ and $0.89\%$, respectively. Across all coarser meshes, the largest deviations are $1.87\%$ for $\eta_{tt}$ and $1.95\%$ for $PR_{tt}$. These results indicate that mesh $N=3$ provides a suitable compromise between computational cost and mesh sensitivity across the investigated geometries.

\section{Results}

\subsection{Data-Driven 3D Geometry Definition}
\begin{figure}[!htbp]
    \centering
    \begin{subfigure}[t]{0.24\textwidth}
        \centering
        \includegraphics[width=\textwidth]{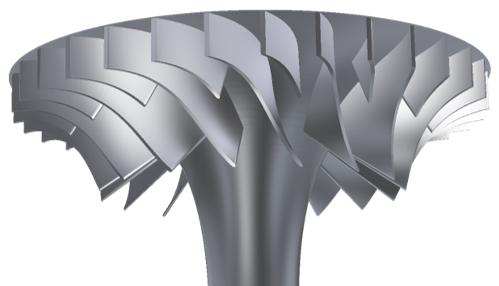}
        \caption{High-$\Delta\dot{m}$.}
        \label{fig:geom_mfr}
    \end{subfigure}\hfill
    \begin{subfigure}[t]{0.24\textwidth}
        \centering
        \includegraphics[width=\textwidth]{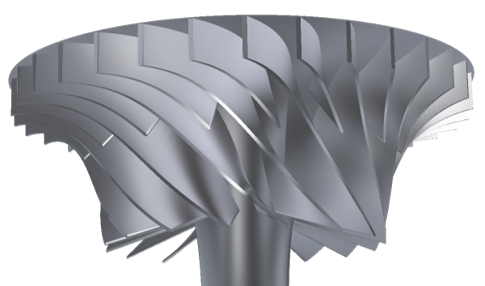}
        \caption{High-$\eta_{tt}$.}
        \label{fig:geom_eff}
    \end{subfigure}\hfill
    \begin{subfigure}[t]{0.24\textwidth}
        \centering
        \includegraphics[width=\textwidth]{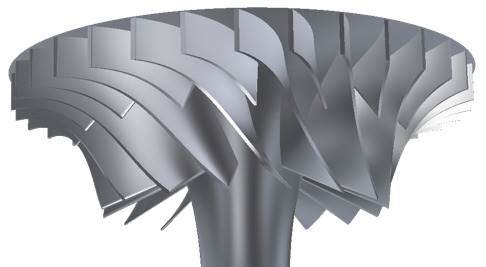}
        \caption{DMB definition.}
        \label{fig:geom_compromise}
    \end{subfigure}\hfill
    \begin{subfigure}[t]{0.24\textwidth}
        \centering
        \includegraphics[width=\textwidth]{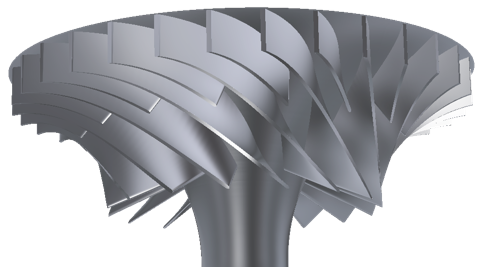}
        \caption{Aungier definition.}
        \label{fig:geom_aungier}
    \end{subfigure}
    \caption{Comparison of the 3D geometries resulting from the mass-flow-range and efficiency optimizations, the compromise DMB definition, and the Aungier reference definition.}
    \label{fig:optimal_geometries}
\end{figure}

The optimization procedure described in Section~\ref{sec:data_driven_definition} resulted in two sets of coefficients, one maximizing mass-flow range and the other maximizing peak total-to-total isentropic efficiency. The corresponding 3D geometry definitions, hereafter referred to as high-$\Delta\dot{m}$ and high-$\eta_{tt}$, are reported in Table~\ref{tab:optimal_3D_definitions} and illustrated in Fig.~\ref{fig:optimal_geometries}.

\begin{table}[!htbp]
\centering
\caption{3D geometry definitions resulting from the mass-flow-range and efficiency optimizations.}
\label{tab:optimal_3D_definitions}
\setlength{\tabcolsep}{1pt} 
\begin{tabular}{lcc}
\hline
Parameter & High-$\Delta\dot{m}$ &High-$\eta_{tt}$ \\
\hline
$w$
& 1.183
& 1.252 \\

$\tau_0$
& $-0.581({r_{2s}}/{r_4})+0.682$
& $-0.091({r_{2s}}/{r_4})+0.329$ \\

$\tau_{1,h}$
& 0
& 0 \\

$\beta_{\mathrm{in},s}$
& $\left(24.22({r_{2s}}/{r_4})+32.74\right)^\circ$
& $\left(25.22({r_{2s}}/{r_4})+45.10\right)^\circ$ \\

$m_{\mathrm{LE}}$
& 0.500
& 0.272 \\

$L_{\mathrm{comp}}/r_4$
& 0.995
& 1.000 \\
\hline
\end{tabular}
\end{table}

The values of $w$ and $L_{\mathrm{comp}}/r_4$ are similar for the two optimized definitions, resulting in comparable meridional contours. Both optimizations also yield $\tau_{1,h}=0$, favoring low intermediate blade angles relative to the prescribed inlet and outlet values. Over the range $0.3<r_{2s}/r_4<0.8$, $\tau_0$ varies from approximately 0.51 to 0.22 for the high-$\Delta\dot{m}$ definition and from 0.30 to 0.26 for the high-$\eta_{tt}$ definition. Overall, these values place the lowest blade angle of the distribution in the first half of the blade, keeping this portion relatively axial, while most of the backsweep develops in the second half.

A more pronounced difference is observed in the inlet shroud blade angle. Over the same range of $r_{2s}/r_4$, $\beta_{\mathrm{in},s}$ varies from approximately $40.0$ to $52.1^\circ$ for the high-$\Delta\dot{m}$ definition and from $52.7$ to $65.3^\circ$ for the high-$\eta_{tt}$ definition. As expected, $\beta_{\mathrm{in},s}$ increases with $r_{2s}/r_4$, consistently with the increase in relative inlet flow angle discussed in Section~\ref{sec:data_driven_definition}. The lower inlet blade angles obtained by the high-$\Delta\dot{m}$ definition are associated with larger blade-passage throat areas.

The blade leading-edge location also differs between the two definitions, with $m_{\mathrm{LE}}=0.500$ for the high-$\Delta\dot{m}$ definition and $m_{\mathrm{LE}}=0.272$ for the high-$\eta_{tt}$ definition. Positioning the leading edge further downstream increases the available throat area. Together, these trends indicate a trade-off between larger throat areas, which favor choke mass flow and consequently mass-flow range, and increased flow guidance, which appears favorable to peak efficiency.

The two optimized sets of coefficients are averaged to obtain a compromise between mass-flow range and peak efficiency. This yields the final 3D geometry definition:

\begin{equation}
\begin{aligned}
    &w = 1.22, \\
    &\tau_0 = -0.34\frac{r_{2s}}{r_4}+0.51, \\
    &\tau_{1,h} = 0, \\
    &\beta_{\mathrm{in},s} =
    \left(24.72\frac{r_{2s}}{r_4}+38.92\right)^\circ, \\
    &m_{\mathrm{LE}} = 0.39,\\
    &\frac{L_{\mathrm{comp}}}{r_4} = 1.00.
\end{aligned}
\label{eq:optimal_3D_geometry_definition}
\end{equation}

The resulting compromise is referred to as the DMB 3D geometry definition. The following sections examine the geometric characteristics produced by the DMB and Aungier definitions across the 82 unseen mean-line geometries forming the validation dataset.

\subsubsection{Meridional Contours}

\begin{figure}[!htbp]
    \centering
        \includegraphics[width=0.75\linewidth]{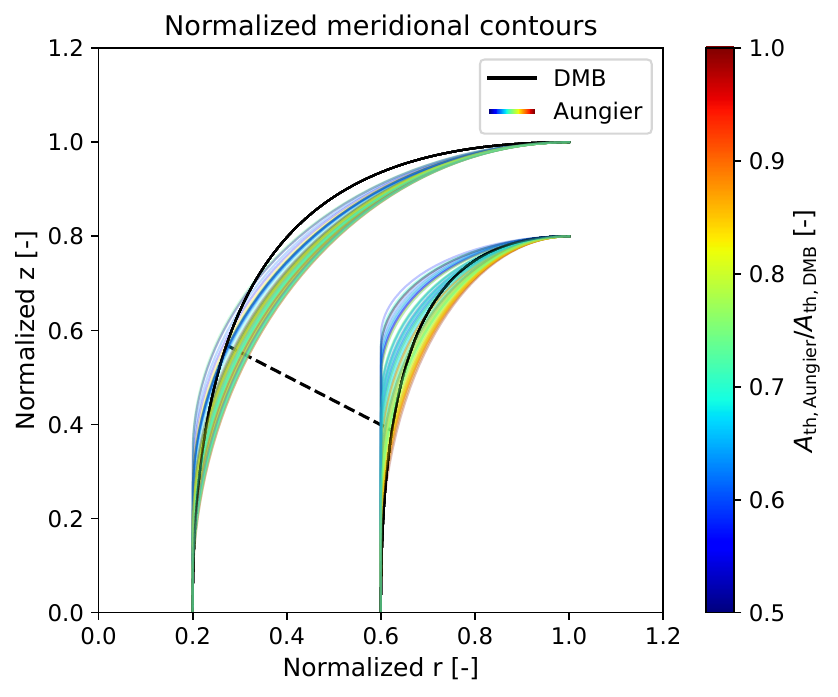}
    
    \caption{Comparison of the normalized meridional contours generated by the DMB and Aungier definitions for the mean-line geometries in the validation dataset. The Aungier contours are color-mapped according to the throat-area ratio $A_{\mathrm{th,Aungier}}/A_{\mathrm{th,DMB}}$.}
    \label{fig:adim_meridional}
\end{figure}

Figure~\ref{fig:adim_meridional} compares the meridional contours generated by the DMB and Aungier definitions for the 82 mean-line geometries in the validation dataset. Since these mean-line geometries differ substantially in absolute size and proportions, their dimensional meridional contours cannot be directly superimposed. To compare only the shape of the meridional contours, each geometry is therefore rescaled to a common reference mean-line geometry defined by $r_{2h}/r_{2s}=0.33$, $r_{2s}/r_4=0.6$, $b_4/r_4=0.2$, and $L_{\mathrm{comp}}/r_4=1$. The axial and radial coordinates are rescaled such that the corresponding inlet and outlet dimensions match this common reference geometry, thereby removing differences associated with the absolute dimensions of the individual mean-line designs.

The Aungier definition produces substantial variability in the normalized meridional contours, whereas the DMB contours collapse onto the same normalized profile by construction. The Aungier contours are color-mapped according to the throat-area ratio $A_{\mathrm{th,Aungier}}/A_{\mathrm{th,DMB}}$, with the throat area evaluated according to the procedure described in Appendix~\ref{app:throat_evaluation}. Aungier geometries with smaller throat areas relative to DMB tend to lie further inside the DMB contours and exhibit larger shroud curvature. Conversely, Aungier geometries with lower shroud curvature tend to provide larger throat areas, approaching those obtained with the DMB definition.

\subsubsection{Blade-Angle Distributions}

\begin{figure}[!htbp]
    \centering
        \includegraphics[width=0.53\linewidth]{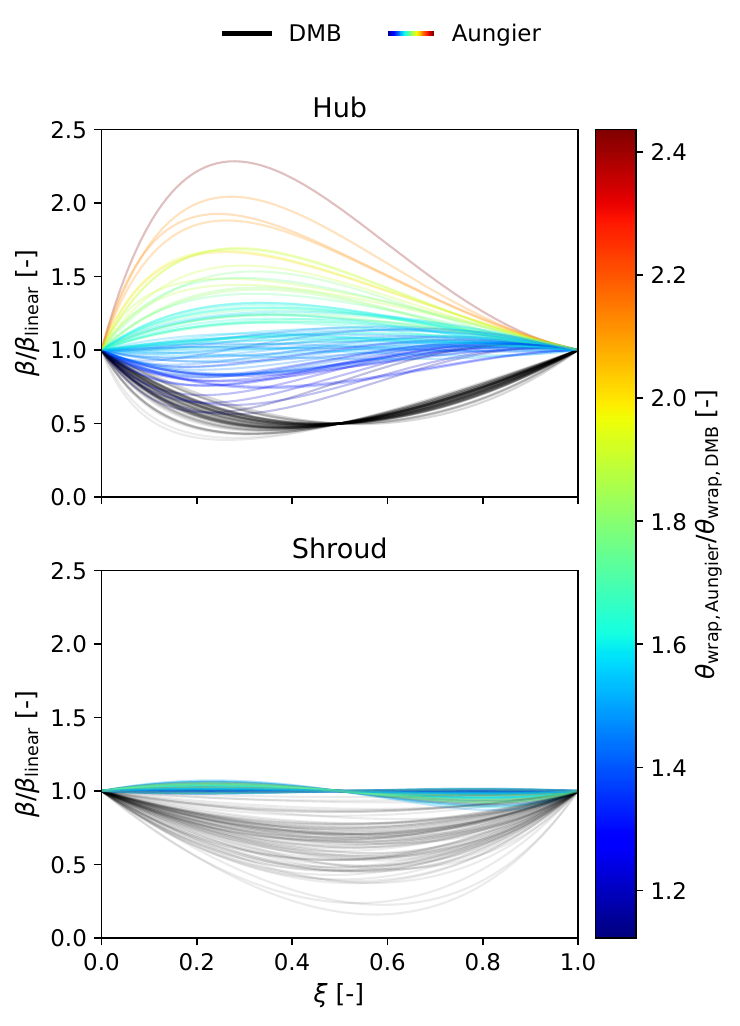}
    
\caption{Comparison of the hub and shroud blade-angle distributions generated by the DMB and Aungier definitions for the 82 mean-line geometries in the validation dataset, normalized by the linear reference distribution $\beta_{\mathrm{linear}}$. The Aungier distributions are color-mapped according to the wrap-angle ratio $\theta_{\mathrm{wrap,Aungier}}/\allowbreak\theta_{\mathrm{wrap,DMB}}$.}
    \label{fig:adim_hub_beta}
\end{figure}

Figure~\ref{fig:adim_hub_beta} compares the blade-angle distributions generated by the DMB and Aungier definitions for the 82 mean-line geometries in the validation dataset. Since the individual designs have different inlet and outlet blade angles, each blade-angle distribution is normalized by a reference distribution obtained by linearly interpolating between its own inlet and outlet values. At each blade-local meridional coordinate $\xi$, the blade angle is divided by the corresponding angle of this linear reference distribution. A normalized value below unity therefore indicates a blade angle below the linear distribution, whereas a value above unity indicates a blade angle above it. This normalization isolates the shape of the blade-angle distribution from differences in the inlet and outlet blade angles of the individual mean-line designs.

The DMB blade-angle distributions remain below the linear reference; a similar behavior is documented in \cite{eisen}. At the hub, the opposite trend is observed for the Aungier definition, whose blade angles generally lie above the linear reference. At the shroud, the Aungier distributions remain close to unity, indicating an approximately linear evolution of the blade angle.

The Aungier distributions are color-mapped according to the wrap-angle ratio $\theta_{\mathrm{wrap,Aungier}}/\allowbreak\theta_{\mathrm{wrap,DMB}}$. The color map indicates that the Aungier definition generally results in larger wrap angles and, consequently, longer blades than the DMB definition.

Overall, the data-driven DMB definition favors comparatively low-curvature meridional contours and blade-angle distributions that remain below the linear reference. Relative to the Aungier geometries, these characteristics are associated with generally larger throat areas and shorter blade passages.

\subsection{Aerodynamic Performance}

The aerodynamic performance of the DMB definition is assessed using the training and validation datasets introduced in Section~\ref{sec:data_driven_definition}. The training dataset is first used to determine how the prescribed DMB and Aungier geometries perform relative to the 3D design spaces explored during the derivation of the data-driven definition. The validation dataset is then used to assess whether the resulting performance trends generalize to previously unseen mean-line geometries.

\subsubsection{Performance on the Training Dataset}

\begin{figure}[!htbp]
    \centering
        \includegraphics[width=0.85\linewidth]{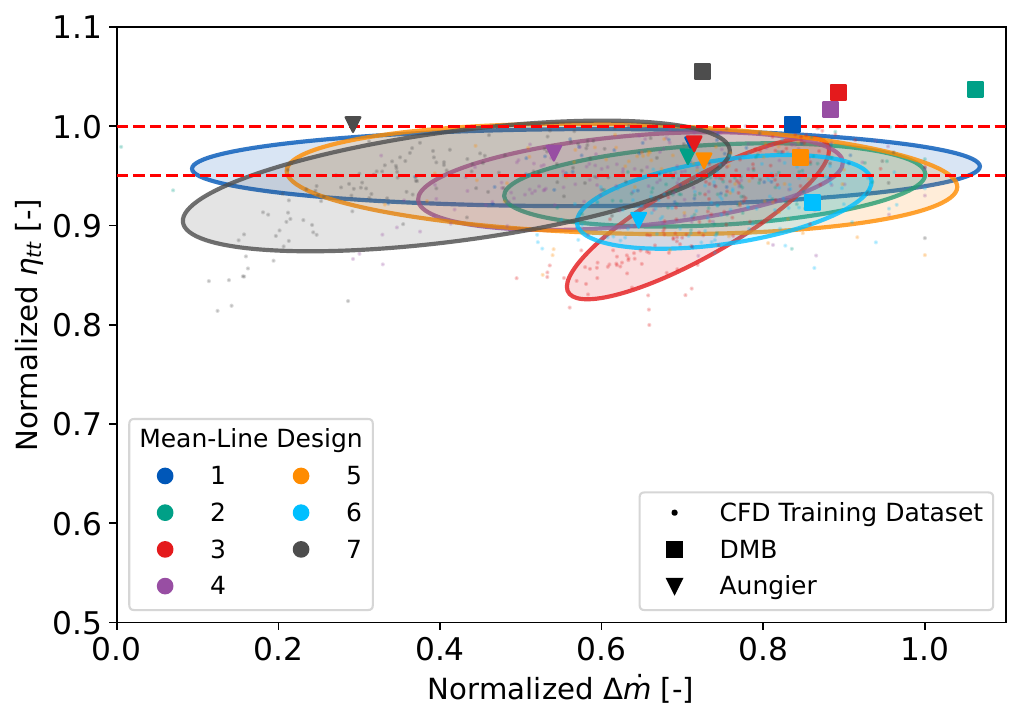}
    
    \caption{Performance of the DMB and Aungier 3D geometry definitions relative to the sampled CFD training datasets for the seven mean-line geometries used to derive the DMB definition. Gaussian distributions are fitted to the sampled performance data, with the region containing 75\% of each distribution highlighted. Design numbers follow nomenclature in Table \ref{tab:selected_meanlines}.}
    \label{fig:dataset_aungier_DMB}
\end{figure}

Figure~\ref{fig:dataset_aungier_DMB} compares the performance of the DMB and Aungier geometries with the approximately 100 3D geometries sampled for each of the seven mean-line designs in the training dataset. To compare the different mean-line geometries on a common basis, mass-flow range and peak efficiency are normalized by the respective maximum values recorded in each CFD dataset, consistently with the normalization introduced in Eq.~\ref{eq:optimization_objectives}. Gaussian distributions are fitted to the CFD performance data of each mean-line geometry, with the region containing 75\% of each distribution highlighted to aid visualization.

The results highlight the considerable influence of 3D geometry on compressor performance. In particular, substantial variations in mass-flow range $\Delta\dot{m}$ are observed while keeping the mean-line geometry fixed. The influence on peak efficiency $\eta_{tt}$ is less pronounced, with the lowest ratio between the worst and best peak efficiencies being approximately 0.8.

The DMB definition achieves both large mass-flow ranges and high peak efficiencies within the sampled design spaces. For some mean-line designs, the DMB geometry also outperforms the best individual 3D geometry contained in the corresponding CFD training dataset. The Aungier definition performs slightly worse than DMB in terms of efficiency and, more notably, mass-flow range.

\subsubsection{Performance on the Validation Dataset: Mass-Flow Range}

For the 82 mean-line geometries in the validation dataset, Fig.~\ref{fig:mfr_comparison} presents the distributions of the DMB-to-Aungier ratios of choke mass flow, rotating-stall mass flow, and mass-flow range. The two geometry definitions result in similar rotating-stall mass flows. In contrast, the DMB definition systematically results in higher choke mass flows and, consequently, larger mass-flow ranges.

The extension of the operating range obtained with the DMB definition is therefore predominantly associated with an increase in the high-flow limit rather than a displacement of the rotating-stall limit. This behavior is consistent with the generally larger throat areas identified for the DMB geometries in Fig.~\ref{fig:adim_meridional}.

\subsubsection{Performance on the Validation Dataset: Peak Efficiency}

\begin{figure}[!htbp]
    \centering

    \begin{subfigure}[b]{0.50\textwidth}
        \centering
        \raisebox{15pt}{%
            \includegraphics[width=\linewidth]{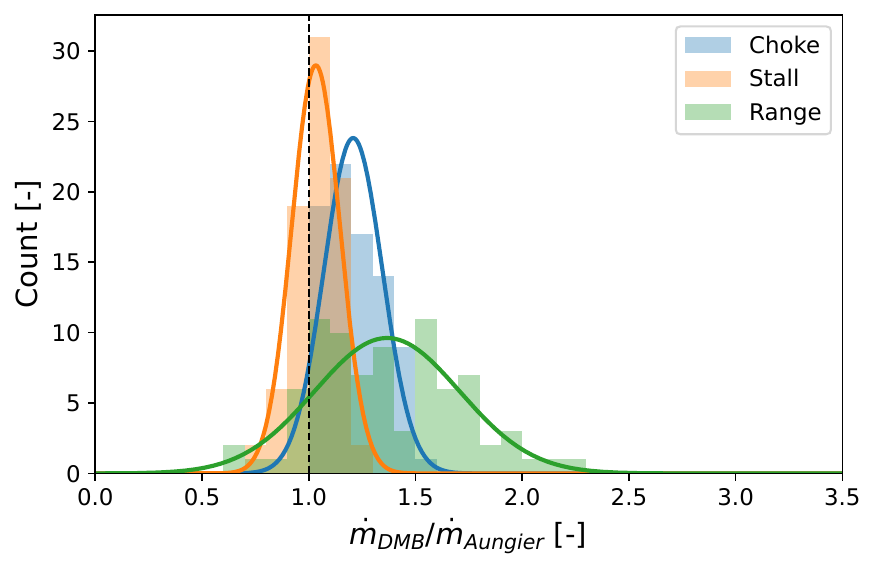}%
        }
        \caption{Distributions of the DMB-to-Aungier ratios of choke mass flow, rotating-stall mass flow, and mass-flow range.}
        \label{fig:mfr_comparison}
        \vspace{20pt}
    \end{subfigure}\hfill
    \begin{subfigure}[b]{0.47\textwidth}
        \centering
        \includegraphics[width=\linewidth]{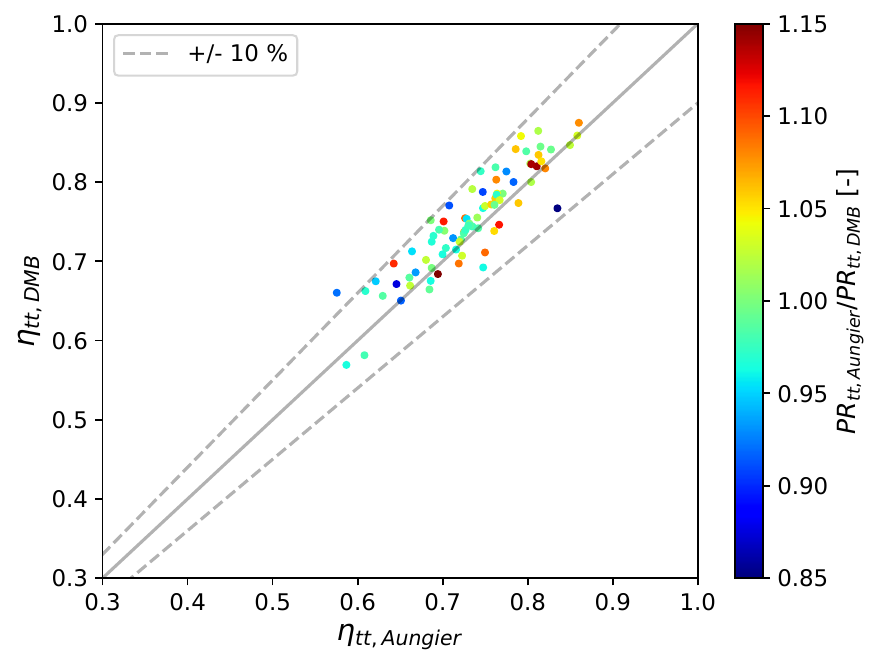}
        \caption{Comparison of peak total-to-total isentropic efficiency $\eta_{tt}$ obtained with the DMB and Aungier 3D geometry definitions. Scatter points are color-mapped according to $PR_{tt,\mathrm{Aungier}}/PR_{tt,\mathrm{DMB}}$.}
        \label{fig:eff_comparison}
    \end{subfigure}

    \caption{Comparison of the aerodynamic performance obtained with the DMB and Aungier 3D geometry definitions across the mean-line designs in the CFD validation dataset.}
    \label{fig:validation_comparison}
\end{figure}

For the same 82 validation mean-line geometries, Fig.~\ref{fig:eff_comparison} presents a parity plot comparing the peak efficiency $\eta_{tt}$ obtained with the DMB and Aungier 3D geometry definitions. The DMB definition generally achieves higher peak efficiencies than the Aungier definition.

The scatter points are color-mapped according to the ratio $PR_{tt,\mathrm{Aungier}}/PR_{tt,\mathrm{DMB}}$, where each pressure ratio is evaluated at the peak-efficiency operating point of the corresponding geometry. The comparison includes cases in which the DMB geometry achieves both higher and lower pressure ratios than the corresponding Aungier geometry, indicating that the observed efficiency improvement is not associated with a systematic shift in pressure ratio.

\subsection{Performance on the Validation Dataset: Loss Breakdown}
\label{sec:loss_analysis_results}

\begin{figure}[!htbp]
    \centering

    \begin{subfigure}[b]{0.48\linewidth}
        \centering
        \includegraphics[width=\linewidth]{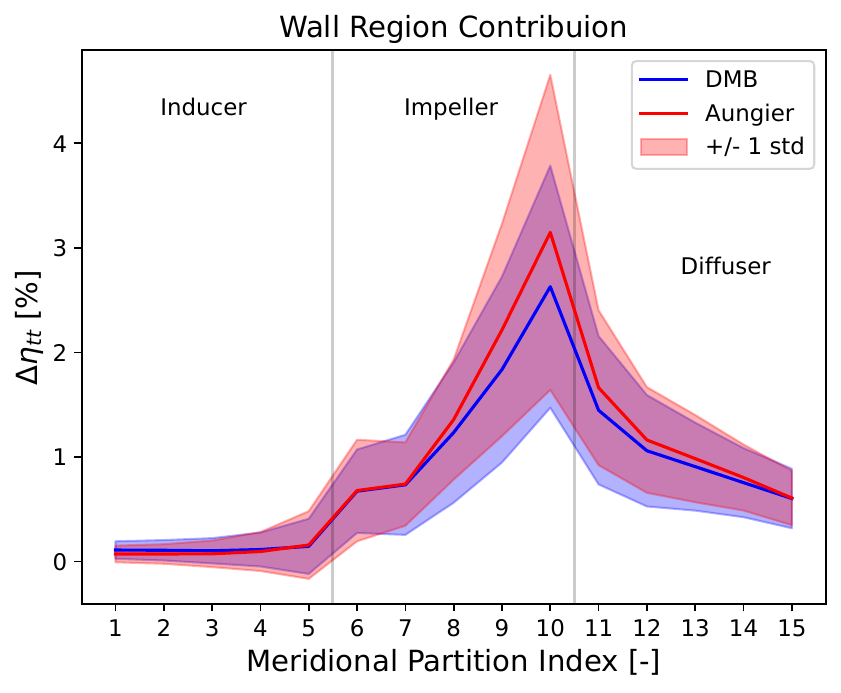}
        \caption{}
        \label{fig:loss_wall}
    \end{subfigure}\hfill
    \begin{subfigure}[b]{0.48\linewidth}
        \centering
        \includegraphics[width=\linewidth]{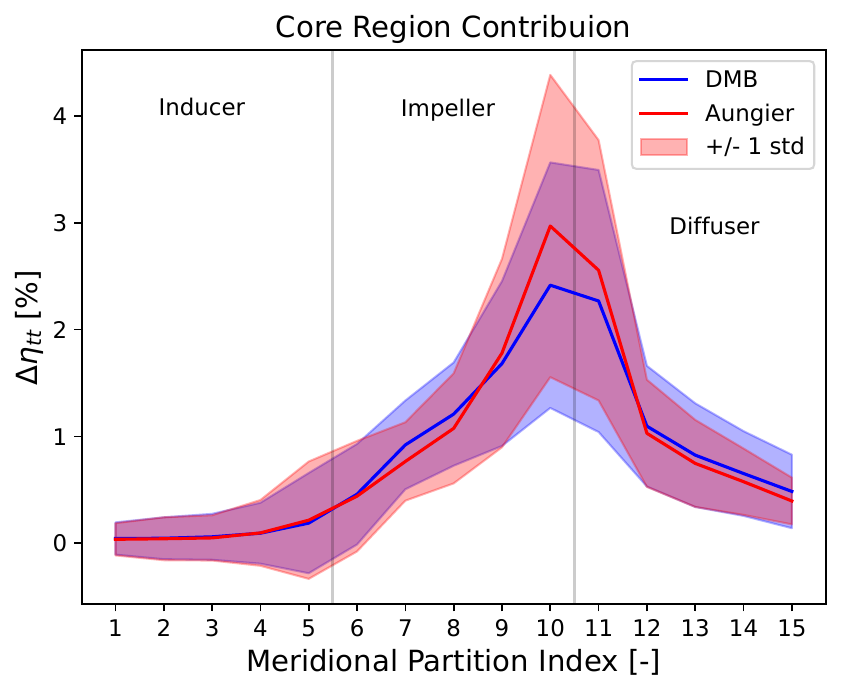}
        \caption{}
        \label{fig:loss_core}
    \end{subfigure}

    \caption{Mean and standard deviation of the efficiency losses across the meridional partitions for the DMB and Aungier 3D geometry definitions. Results are shown for (a) the wall region and (b) the core region.}
    \label{fig:loss_breakdown}
\end{figure}

The differences in peak efficiency observed across the validation dataset are further investigated through a spatial breakdown of the aerodynamic losses. Figure~\ref{fig:loss_breakdown} reports the mean and standard deviation of the efficiency losses in different meridional partitions for the wall and core regions, respectively. Meridional partitions 1--5 correspond to the inducer, partitions 6--10 to the impeller, and partitions 11--15 to the diffuser. Further details on the definition of the meridional partitions and efficiency loss are provided in Appendix~\ref{app:loss_decomposition}.

Figure~\ref{fig:loss_wall} shows that the DMB geometries exhibit lower mean losses throughout the wall region. For both geometry definitions, the largest losses are concentrated in the final meridional sections of the impeller and the initial sections of the diffuser. A similar trend is observed in the core region in Fig.~\ref{fig:loss_core}. The DMB geometries generally exhibit lower losses, with the exception of the region near the impeller inlet and, to a lesser extent, along the diffuser. As in the wall region, the largest losses are concentrated toward the end of the impeller and at the beginning of the diffuser.

\subsection{Limitations}

The proposed data-driven 3D geometry definition is subject to two main limitations. First, the adopted parameterization relies on a limited number of control points to define the meridional contours and blade-angle distributions. Furthermore, the blades were defined using ruled surfaces, with zero rake angle and a fixed relative position of the splitter-blade leading edge. While these assumptions allow the 3D geometry to be described with relatively few parameters, they restrict the range of geometries that can be explored. Consequently, potentially more favorable geometries may exist outside the investigated design space.

Second, the functional dependence of the 3D geometry on the mean-line geometry was prescribed prior to optimization. An initial attempt to derive a 3D geometry definition independent of the mean-line design did not yield satisfactory results. Consequently, a dependence on $r_{2s}/r_4$ was introduced based on its influence on the inlet velocity triangles \cite{rusch}. However, other relationships between mean-line parameters and 3D geometric features may exist and were not explored. The resulting definition is therefore limited to the dependencies considered in the adopted parameterization.

\FloatBarrier
\section{Conclusion}

This work investigated the influence of 3D geometry on compressor performance across a broad range of mean-line designs and used the resulting CFD data to derive a data-driven 3D geometry definition. Approximately 100 3D geometries were evaluated for each of seven mean-line geometries by varying the meridional contours, blade-angle distributions, leading-edge position, and compressor axial length. The resulting datasets demonstrate that these degrees of freedom substantially affect the achievable operating mass-flow range and also influence peak total-to-total isentropic efficiency.

Second-order polynomial models fitted to the seven CFD datasets were combined to derive a data-driven 3D geometry definition targeting both mass-flow range and peak efficiency. On the training mean-line geometries, the resulting DMB definition achieves large mass-flow ranges and high peak efficiencies relative to the sampled 3D design spaces and performs better than the reference Aungier definition. The comparison was subsequently extended to 82 previously unseen mean-line geometries, for which both DMB and Aungier geometries were simulated with CFD. The out-of-sample results confirm that the aerodynamic trends observed on the training designs persist across the broader mean-line design space: DMB generally provides larger mass-flow ranges and higher peak efficiencies. The increase in operating range is primarily associated with higher choke mass flows, whereas the rotating-stall limits remain comparatively similar. The higher peak efficiencies are associated to lower losses both in wall and core regions of the machines.

The geometric comparison identifies two recurring characteristics of the DMB definition: low-curvature meridional contours and blade-angle distributions that remain predominantly below the corresponding linear distributions. Relative to the Aungier definition, these characteristics are associated with generally larger throat areas, lower blade wrap, and shorter blades.

In total, the investigation involved 11601 CFD simulations, encompassing both the generation of the training datasets and the subsequent validation across previously unseen mean-line geometries. Beyond the aerodynamic performance achieved within the investigated design space, the proposed definition provides a consistent procedure for constructing a 3D geometry from a prescribed mean-line design. Such a prescription can reduce the variability introduced by otherwise unspecified 3D geometric choices when generating CFD datasets for the development and calibration of centrifugal-compressor mean-line models.

\section*{Acknowledgements}
The authors would like to thank Davide Lisi and Gabriele Iovanna for their contributions to the development of the 3D geometry parameterization.

\FloatBarrier
\section*{Nomenclature}
\begin{multicols}{2}
\small
\setlist[description]{itemsep=0pt,parsep=0pt,topsep=2pt}

\begin{description}[leftmargin=2.7cm,style=multiline,labelwidth=2.4cm]

\item[$a$] speed of sound
\item[$A_{\mathrm{th}}$] Throat area
\item[$b$] Blade height
\item[$C_1$--$C_8$] Optimization coefficients
\item[$d$] Diameter
\item[$D_i$] Flow-field subdomain
\item[$D_s$] Specific diameter
\item[$e_{\mathrm{tip}}$] Tip clearance
\item[$f$] CFD surrogate model
\item[$J$] Optimization objective
\item[$k_s$] Equivalent sand-grain roughness
\item[$K$] Aungier blade-angle coefficient
\item[$L_{\mathrm{comp}}$] Compressor axial length
\item[$m$] Normalized meridional coordinate
\item[$\dot{m}$] Mass flow rate
\item[$M_U$] Machine Mach number
\item[$N_s$] Specific speed
\item[$p$] Blade pitch
\item[$P$] Pressure
\item[$\mathbf{P}$] B\'ezier control point
\item[$PR$] Pressure ratio
\item[$r$] Radius
\item[$R_a$] Arithmetic mean roughness
\item[$s$] Specific entropy
\item[$t$] Blade thickness / B\'ezier curve parameter
\item[$T$] Temperature
\item[$U$] Tip speed
\item[$w$] Intermediate B\'ezier control point weight
\item[$z$] Axial coordinate
\item[$Z$] Number of blades
\end{description}
\noindent\textbf{\textit{Greek Symbols}}
\begin{description}[leftmargin=2.7cm,style=multiline,labelwidth=2.4cm]
\item[$\alpha$] Flow angle
\item[$\beta$] Blade angle
\item[$\Delta\dot{m}$] Mass-flow range
\item[$\Delta s$] Specific entropy production
\item[$\Delta\eta_{tt}$] Efficiency-loss contribution
\item[$\eta_{tt}$] Total-to-total isentropic efficiency
\item[$\rho$] Density
\item[$\tau_0$] Parameter for x-coordinate of B\'ezier control point in blade angle distribution
\item[$\tau_{1,h}$] Parameter for y-coordinate of B\'ezier control point in hub blade angle distribution
\item[$\tau_{1,s}$] Parameter for y-coordinate of B\'ezier control point in shroud blade angle distribution
\item[$\tau_w$] Wall shear stress
\item[$\phi$] Flow coefficient
\item[$\theta_{\mathrm{wrap}}$] Blade wrap angle
\item[$\xi$] Blade-local normalized meridional coordinate

\end{description}

\noindent\textbf{\textit{Subscripts}}

\begin{description}[leftmargin=2.7cm,style=multiline,labelwidth=2.4cm]
\item[$0$] Total / stagnation property
\item[$1$] Inducer inlet
\item[$2$] Impeller inlet
\item[$4$] Impeller outlet
\item[$5$] Diffuser outlet
\item[$7$] Volute outlet

\item[$\mathrm{evap}$] Evaporation condition
\item[$h$] Hub
\item[$\mathrm{in}$] Inlet
\item[$\mathrm{LE}$] Leading edge
\item[$\max$] Maximum
\item[$\mathrm{out}$] Outlet
\item[$s$] Shroud
\item[$\mathrm{sh}$] Superheat
\item[$\mathrm{stall}$] Rotating-stall condition
\item[$\mathrm{choke}$] Choke condition
\item[$t$] Turbulent quantity
\item[$tt$] Total-to-total

\end{description}

\noindent\textbf{\textit{Abbreviations}}

\begin{description}[
    leftmargin=2.7cm,
    style=multiline,
    labelwidth=2.4cm,
    font=\normalfont
]

\item[BEP] Best-efficiency point
\item[CFD] Computational fluid dynamics
\item[DMB] Data-Driven Mean-Line-Based
\item[HVAC] Heating, Ventilation and Air Conditioning
\item[RANS] Reynolds-averaged Navier-Stokes
\item[RGP] Real-gas property
\item[SST] Shear-stress transport

\end{description}

\end{multicols}
\printbibliography[title={References}]
\FloatBarrier

\appendix

\section{Throat Area Evaluation}
\label{app:throat_evaluation}

\begin{figure}[!htbp]
    \centering
    \includegraphics[width=0.58\linewidth]{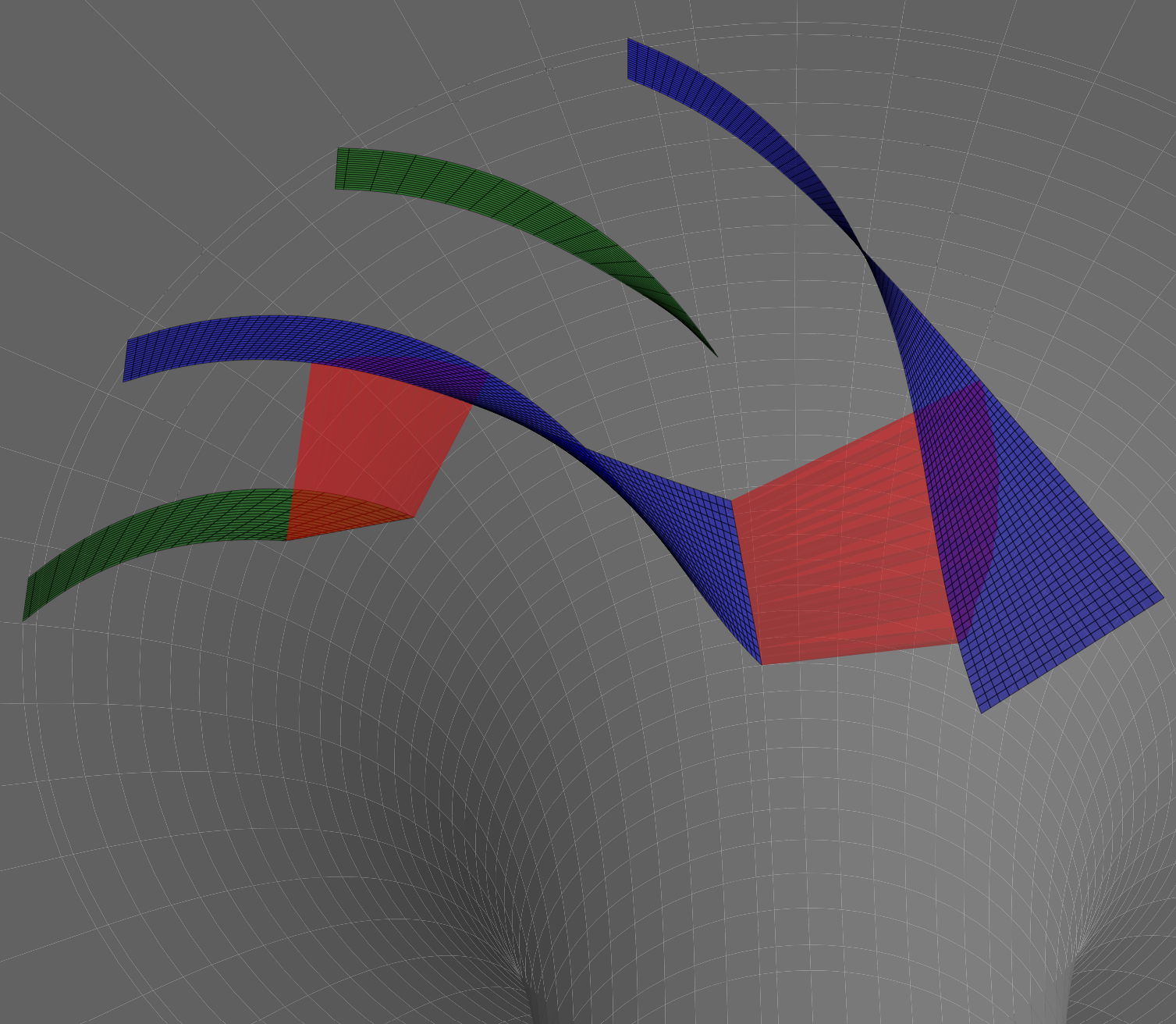}
    \caption{Geometrical construction used to evaluate the blade-passage throat area. The main and splitter blades are shown in blue and green, respectively. The surface grids represent the isospan and isomeridional discretization used to identify the local minimum-distance segments defining the throat surface. The throat surfaces are highlighted in red.}
    \label{fig:blade_throat}
\end{figure}

The throat area is evaluated geometrically based on the minimum distance between adjacent blade surfaces. The blade surfaces are discretized using a grid of isospan and isomeridional lines, as illustrated in Fig.~\ref{fig:blade_throat}. At each isospan, the pair of points exhibiting the minimum Euclidean distance between the two adjacent blade surfaces is identified. Repeating this procedure across the blade span defines a set of minimum-distance segments that form the throat surface.

The throat surface is discretized into quadrilateral elements bounded by the minimum-distance segments at two consecutive isospans. For each quadrilateral, the surface area is evaluated using both possible triangulations and their average is retained. The total throat area is then obtained by summing the resulting elemental areas across the blade span. The same procedure is applied separately to the passage between adjacent main blades and to the passage between a main blade and a splitter blade. The throat area is then defined as the smaller of the values obtained for these two passages.

Figure~\ref{fig:blade_throat} illustrates the geometrical construction used for the throat evaluation. The main blade is shown in blue and the splitter blade in green, while the surface grids indicate the isospan and isomeridional lines used to discretize the blade surfaces. The throat surfaces are highlighted in red.

\FloatBarrier
\section{Loss Breakdown}
\label{app:loss_decomposition}

Aerodynamic losses are quantified through entropy production, which accounts for viscous dissipation and heat conduction arising from both mean and turbulent flow fluctuations. The mean-flow contributions are directly evaluated from the RANS solution, whereas the turbulent contributions require additional modeling. In this work, turbulent viscous entropy production is estimated following Kock and Herwig~\cite{kock2005entropy}, using the dissipation rate of turbulent kinetic energy, while turbulent heat-conduction entropy production is approximated using the turbulent thermal conductivity~\cite{moore}. Furthermore, since wall functions do not resolve the near-wall velocity gradients, entropy production in wall-adjacent cells is estimated using the formulation proposed by Walsh and McEligot~\cite{walsh2008relation}. These approximations allow the entropy production rate to be evaluated throughout the computational domain. A more detailed description of the methodology is provided by Soukhmane and Schiffmann~\cite{soukhmane2026mapping}.

\begin{figure}[!htbp]
    \centering
    \begin{minipage}[t]{0.49\linewidth}
        \centering
        \includegraphics[width=\linewidth,height=42mm,keepaspectratio]{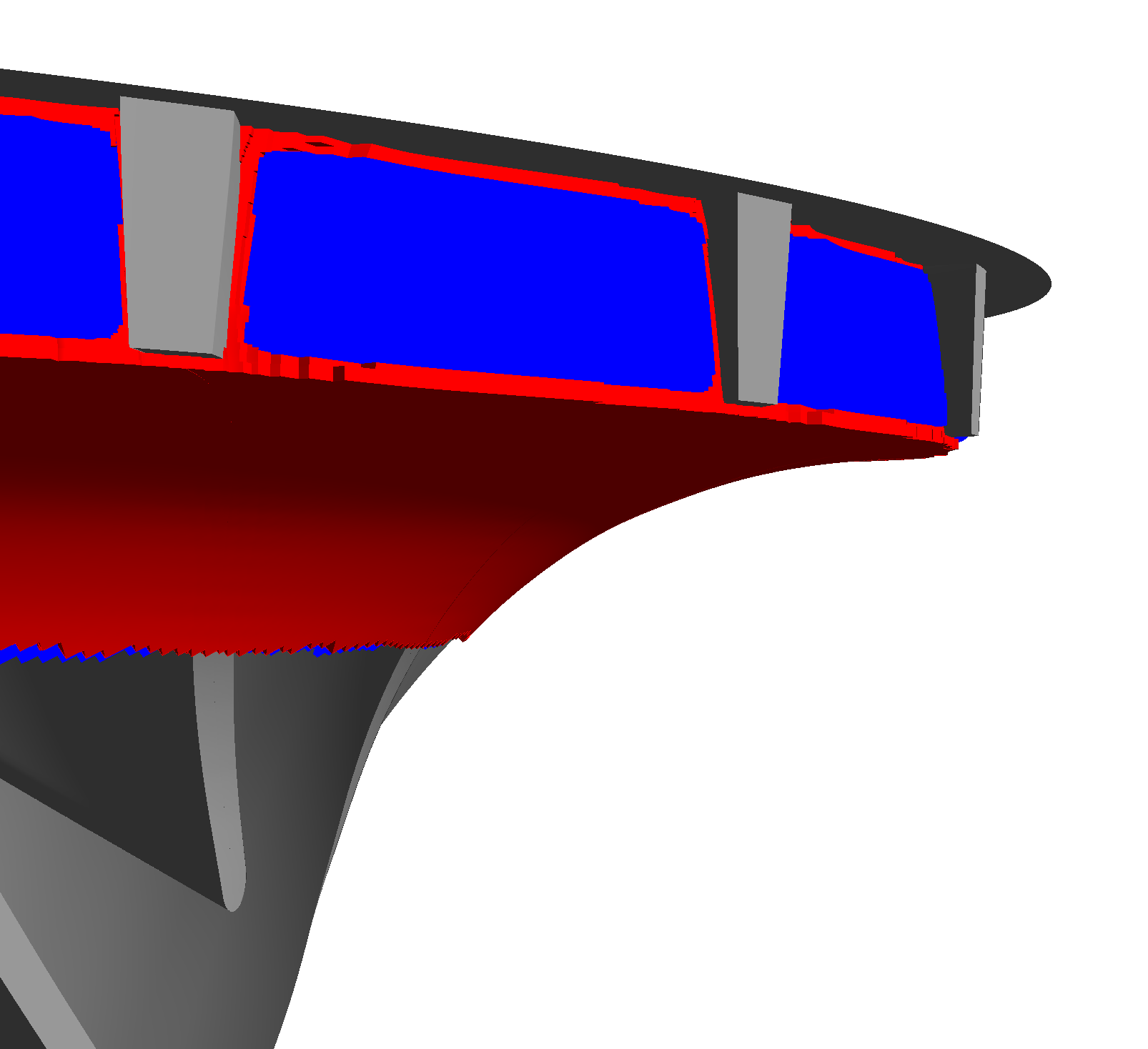}
\caption{Example of a meridional partition. The wall region is shown in red and the core region in blue.}
    \label{fig:domainbreakdown}
    \end{minipage}\hfill
    \begin{minipage}[t]{0.49\linewidth}
        \centering
        \includegraphics[width=\linewidth,height=42mm,keepaspectratio]{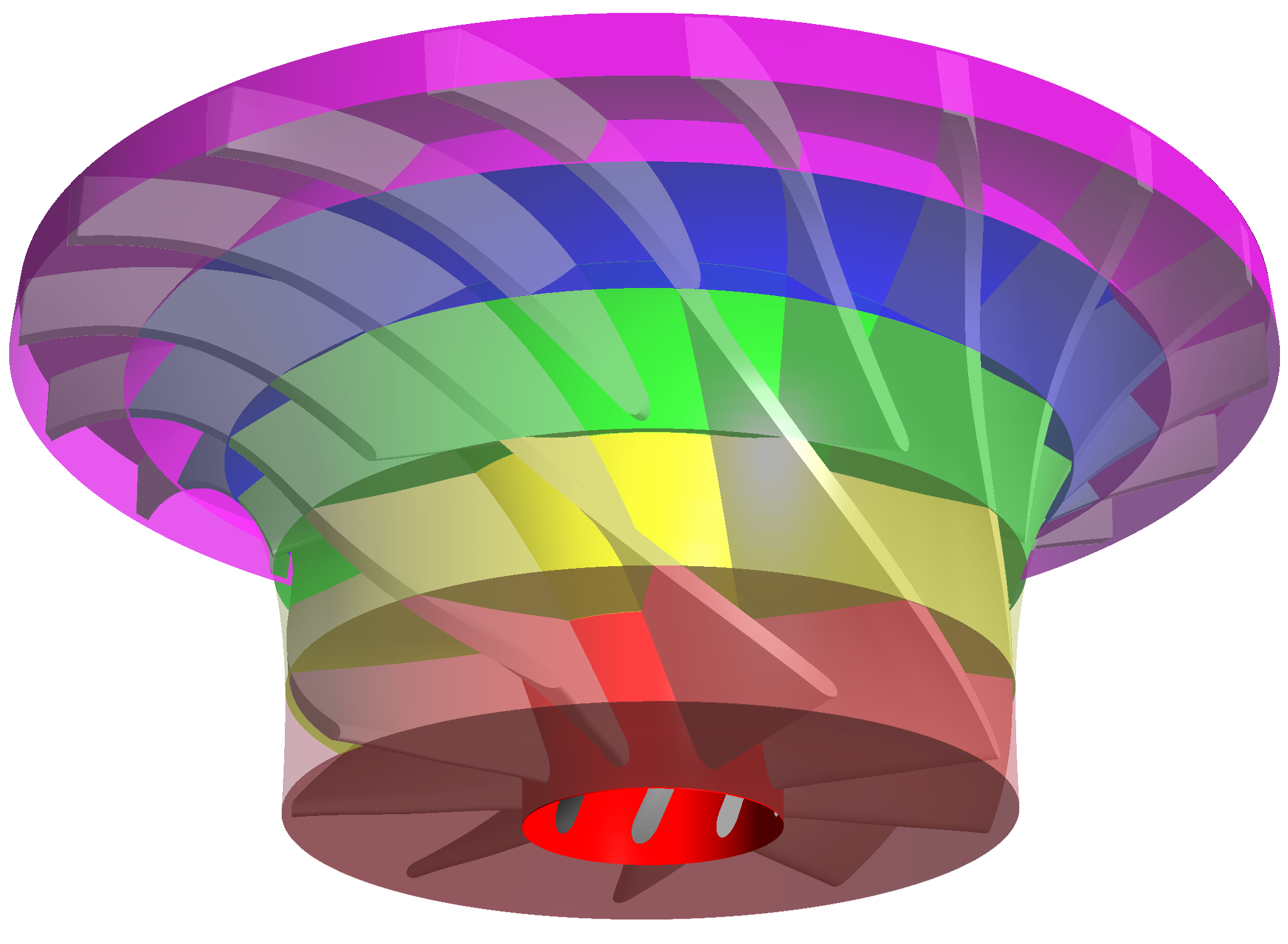}
\caption{Meridional partitions of the impeller, each shown in a different color. The boundaries of each partition correspond to constant values of the normalized meridional length $m$.}
    \label{fig:impellerbreakdown}
    \end{minipage}
\end{figure}

Entropy production has been employed in several studies to investigate and decompose aerodynamic losses in turbomachinery~\cite{zhang2022detailed,zlatinov2011turbine,sierra2016computational,li2017study}. In the present work, the loss breakdown is performed through the following steps:

\begin{enumerate}
    \item Define the flow regions $D_i$ associated with the different loss contributions. The inducer, impeller, and diffuser are each divided into five partitions along the meridional direction, which are further subdivided into wall and core regions using a reference wall distance of $y^+=500$. Figure~\ref{fig:domainbreakdown} illustrates an example of this decomposition.

    \item Integrate the entropy production rate within each region $D_i$ to obtain its contribution, $\Delta s_i$, to the total specific entropy production, $\Delta s_{tot}$.

    \item Convert the specific entropy production contributions into proportional total-to-total efficiency losses, $\Delta\eta_{tt,i}$, according to
    \begin{equation}
    \Delta\eta_{tt,i} =
    \frac{\Delta s_i}{\Delta s_{\mathrm{tot}}}
    (1-\eta_{tt}).
    \end{equation}
    Thus, each region contributes to the total efficiency loss in proportion to its share of the total entropy production.
\end{enumerate}

\end{document}